\documentclass[aps,prd,amsfonts,amsmath,nofootinbib,tightenlines,preprint,showpacs,longbibliography,superscriptaddress,notitlepage]{revtex4-2}
\pdfoutput=1

\usepackage{graphicx}
    \graphicspath{ {./figures/} }
\usepackage{amsmath,amssymb,amsfonts}
\usepackage{array}
\usepackage{hyperref}
\usepackage{subcaption}
\usepackage{booktabs}

\usepackage{xcolor}

\begin{document}

\title{PTA-informed predictions of new physics at higher frequencies}

\author{Jeremy M. Wachter}
\email{wachterj@wit.edu}
\affiliation{School of Sciences \& Humanities, Wentworth Institute of Technology, Boston, MA 02115, USA}

\author{Matthew C. Lombardo}
\email{lombardom@wit.edu}
\affiliation{School of Sciences \& Humanities, Wentworth Institute of Technology, Boston, MA 02115, USA}

\begin{abstract}
    We show how using prior distributions informed by pulsar timing array datasets enables more accurate reconstructions of gravitational-wave backgrounds (GWBs) produced by new physics sources at higher frequencies. Informed priors allow us to break degeneracies in the reconstructed parameter-space, so long as the injected parameters are reasonably near to the most-likely region of the prior distributions and the resulting signal is above the instrumental noise floor. We apply this technique to forecasts of GWBs from stable cosmic strings, collapsing domain walls, and first-order phase transitions, using public NANOGrav 15-year datasets, as seen in the LISA band. Domain walls illustrate how informed priors may be effectively used; cosmic strings illustrate a case where informed priors make little impact on reconstructability; and phase transitions are used to test pitfalls in the approach.
\end{abstract}

\maketitle

\newpage

\section{Introduction}

Gravitational wave science is in a liminal stage of development. There has been over a decade of data for confirmed detections of transient waves at higher frequencies~\cite{PhysRevLett.116.061102}, and several years since promising signs of a stochastic gravitational-wave background (GWB) at nanohertz frequencies~\cite{NANOGrav:2023gor,Antoniadis:2023rey,Reardon:2023gzh,Xu:2023wog}. In the coming decades, many more experiments will come online, probing the millihertz to decahertz regimes, and providing a wealth of data. This raises a question: how do we most effectively use this data?

This work seeks to develop an answer in the specific instance of using information from nanohertz studies of GWBs to forecast detectability of new physics signals in these future experiments. This information is provided by pulsar timing arrays (PTAs), one of two current classes of experiment reporting gravitational-wave data, alongside kilometer-scale ground-based interferometers like LIGO (in the decahertz+). Given the large number of predicted GWBs from new physics signals, these data---and the results of the analyses by the collaborations which produce them---are of particular interest to particle and cosmology theorists seeking constraints on proposed models, as well as the collaborations involved in building the future detectors.

Typical interactions with these data are limited. Two common modes are 1) results are taken to set a bound on parameter-space for further agnostic searches, or 2) confidence intervals are taken as providing evidence for a particular model. Yet in the era of open data and open software, there is much more which can be done with these data! In particular, consider the following situation. A PTA collaboration collects some data and tests several new-physics models for how well those models can explain the data. They start with ``na\"ive'' priors on the models' parameters---typically, uniform in the parameter or the logarithm of the parameter---and end up with posterior distributions showing the regions of parameter-space best able to explain the data.

These posterior distributions are the information we'll use in this work: updates to the na\"ive starting point based on actual observations. Such information will allow us to break parameter degeneracies, allowing for accurate reconstructions of new physics model parameters which are otherwise unrecoverable. Specifically, we find that informed priors aid in the reconstruction of new physics signals at higher frequencies when the following conditions are met:
\begin{enumerate}
  \item The signal is loud in the higher-frequency detector.
  \item The model's parameters lead to a degeneracy in the signal as seen at higher frequencies.
  \item The specific parameters which give rise to the signal are reasonably close to the most-likely values of the informed priors.
\end{enumerate}
In our runs, the third condition is a choice made upon injection, and so we can always select for it; of course in nature it is beyond our control. The first two conditions are met for our domain walls model, allowing us to break the degeneracy and accurately recover specific parameter values which meet the third condition. The second condition is not met for cosmic strings, and thus informed versus na\"ive priors make little difference. The first condition is not met for phase transitions, but in the absence of proper diagnostics, the parameter estimation routine can confidently report incorrect results. We will discuss all of these cases in more detail below.

For concreteness, we'll use results from the fifteen-year data release of the North American Nanohertz Observatory for Gravitational Waves (NANOGrav)~\cite{the_nanograv_collaboration_2023_7967585}; specifically, the Markov Chain Monte Carlo (MCMC) chains output by analysis of the data for the presence of new physics signals~\cite{NP-chains,Afzal_2023}. Our higher-frequency forecast will be to the millihertz band, using the Laser Interferometer Space Antenna (LISA) as a future detector.

In Sec.~\ref{sec:methods}, we explain our methodology for performing parameter reconstruction, including details of the new physics models, the LISA noise model, and how we construct the priors from the NANOGrav 15-yr data products. In Sec.~\ref{sec:results}, we show and discuss the results of performing searches for a subset of new physics models at various points in their parameter space. We conclude in Sec.~\ref{sec:discussion}.

\section{Methodology}\label{sec:methods}

The three ingredients needed here are 1) a model for the new physics signal under consideration, along with PTA-informed results for that model's parameters; 2) a model for the future detector's sensitivity, as well as reasonable assumptions about its operational lifespan; and 3) a flexible computational pipeline to perform parameter estimation.\footnote{Perhaps one should add ``4) data to fit to'', but we'll be making our own here using 1) \& 2).} We explain our recipe in the following subsections.

\subsection{New physics signals}\label{ssec:np-models}


The early universe is, it seems, rife with physics beyond the standard model. The NANOGrav 15-yr search for new physics looked for stochastic backgrounds from five different categories of cosmological origin, most of which had multiple sub-categories representing different well-motivated models, for a total of fifteen gravitational-wave background searches. Our ambitions here will be a bit more humble; we focus on three of the categories and look at one representative model from each. Specifically, we will look at gravitational wave backgrounds from: stable cosmic strings using numerical, simulation-derived templates (\texttt{STABLE-N} in the language of Ref.~\cite{Afzal_2023}); domain walls decaying to standard-model particles (\texttt{DW-SM}); and first-order phase transitions (FOPTs) whose GW production is driven by bubble collisions (\texttt{PT-BUBBLE}).

The selection of these three categories is largely pragmatic: the two categories we do not study, inflationary gravitational waves and scalar-induced gravitational waves, cut off before reaching the LISA band, while strings, walls, and bubbles can all (at least in some points of parameter-space) produce a detectable signal in LISA (cf. Fig.~4 of Ref.~\cite{Afzal_2023}). Our choice of sub-models we justify as follows:
\begin{itemize}
  \item Stable cosmic strings are preferred over metastable cosmic strings because the added parameter is only effective at low frequencies, i.e., in the PTA band for any signal NANOGrav might have seen. Of the stable models, the numerical one should be the most accurate to a GWB produced by string networks found in nature.\footnote{Superstrings' GWB in Ref.~\cite{Afzal_2023} is just the stable cosmic string GWB with an overall scale factor as a free parameter, which doesn't meaningfully change the detectability in LISA.}
  \item Domain walls decaying to standard-model particles are preferred over domain walls decaying to dark radiation by parsimony, since the latter requires new particle species as well as a new symmetry-breaking process. Note that both models used are two-parameter models with the exact same spectral shape, although the \texttt{DW-SM} parameter space does allow for a bit more exploration of signals in the LISA band.
  \item Bubble-collision-driven GW production is preferred over sound-wave-driven GW production because the sound-wave high-frequency slope is steeper and thus effectively invisible in the LISA band.
\end{itemize}
That said, these are just preferences; all of the fifteen models are viable candidates, and all of them could be studied in the manner described in this work for some future detector. The sound-wave-driven phase transitions, inflationary GWs, and scalar-induced GWs could potentially be seen in a microhertz-range GW detector~\cite{Blas:2021mqw,Blas:2026xol,Boddy:2026ykn}.

For the full details of the models, we refer the reader to Ref.~\cite{Afzal_2023}; strings are Sec.~5.4, walls are Sec.~5.5, and phase transitions are Sec.~5.3 thereof. The important points we sketch here, starting by noting that when we talk about ``a gravitational-wave background'' or ``the spectrum'', we're referring to the signal expressed as the fractional energy density in gravitational waves as a function of frequency,
\begin{equation}\label{eqn:Omega}
  \Omega_\text{gw}(f;\vec\theta) = \frac{8\pi G}{3H_0^2}f\frac{d\rho_\text{gw}}{df}(f;\vec\theta) = \frac{2\pi^2}{3H_0^2}f^3S(f;\vec\theta)\,,
\end{equation}
where $\vec\theta$ are the parameters of the new-physics model in question, $\rho_\text{gw}$ is the energy density in gravitational waves, and for completeness we include the connection to $S$, the power spectral density (PSD) of the signal.

The stable, numerically-derived cosmic string model is based on Refs.~\cite{Blanco-Pillado:2011egf,Blanco-Pillado:2017oxo}, and is made available \href{https://cosmos.phy.tufts.edu/cosmic-string-spectra/}{as data tables} by the authors. The general shape, from low to high frequencies, is one of a rising power-law slope, a ``bump'' in the spectrum caused by string loops produced in the radiation era emitting in the matter era, a series of downwards ``steps'' induced by changes to the relativistic degrees of freedom across the universe's lifetime, and finally a high-frequency ``plateau'' due to emission from the radiation era. (At very high frequencies, beyond the LISA window for all strings we consider, the spectrum is cut off with a falling power-law slope.) This GWB is described by a single parameter, $G\mu$, often called the \emph{string tension}; $\mu$ is the mass per unit length of the string, which scales with the square of the energy scale of the string network formation, and thus $G\mu$ is a measure of a string's coupling to gravity.

The domain-wall model is a broken power-law (BPL), given by
\begin{equation}\label{eqn:Omega-DW}
  \Omega_\text{gw}^\text{DW} = \frac{3\mathcal{D}\epsilon\alpha_*^2}{32\pi}\mathcal{S}(f/f_p;a,b,c)\,,\qquad \mathcal{S}(x;a,b,c) = \frac{(a+b)^c}{(bx^{-a/c}+ax^{b/c})^c}\,,
\end{equation}
where $\mathcal{D}$ is a redshift dilution factor (Eq.~(35) of Ref.~\cite{Afzal_2023}) and $\epsilon=0.7$ is an efficiency parameter taken from simulations~\cite{Hiramatsu:2013qaa}. The BPL model follows from the idea that if a domain wall network is formed at some point in the universe's history, it must decay in order to avoid overclosing the universe and putting the existence of domain walls in tension with cosmic microwave background observations. One resolution to this is to have the walls decay at a specific temperature $T_*$, e.g., by turning on an explicit symmetry-breaking term to make one of the degenerate vacuum states preferred. Thus most of the energy in gravitational waves from domain walls is injected at a frequency proportional to this decay temperature, $f_p\propto T_*$, producing a bump-like spectrum. The height of the spectrum is set by the second physical parameter, $\alpha_*$, which is the fraction of the total energy density in domain walls at $T_*$.

The bump itself is modeled geometrically by three parameters $a$, $b$, and $c$; the spectrum goes like $f^a$ at low frequencies and like $f^{-b}$ at high frequencies, with a peak smoothness parameterized by $c$. We follow Ref.~\cite{Afzal_2023} and fix $a=3$ always, based on causality arguments. Theoretical calculations for different models of domain-wall production, growth, and annihilation give different values for $b$ and $c$; following results from simulations~\cite{Hiramatsu:2013qaa}, we fix $b=1$ and $c=1$ in all of our runs.

The phase-transition model is also a broken power-law,
\begin{equation}
  \Omega_\text{bc} = \mathcal{D}\tilde{\Omega}_\text{bc}\left(\frac{\alpha_*}{1+\alpha_*}\right)^2\left(H_*R_*\right)^2\mathcal{S}(f/f_b;a,b,c)
\end{equation}
where $\mathcal{D}$ is again a redshift dilution factor, $\tilde{\Omega}_\text{bc}=0.0049$ is a normalization from simulations~\cite{Jinno:2016vai}, and $\mathcal{S}$ is the same as for domain walls, times an additional normalization factor $1/\mathcal{N}$ such that the logarithmic integral of $\mathcal{S}/\mathcal{N}$ is normalized to $1$.\footnote{The efficiency parameter $\epsilon$ fulfilled this role for domain walls.} Here, the first-order phase transition from a higher false vacuum state to a lower true vacuum state causes the percolation of ``bubbles'' of true vacuum throughout the universe. These bubbles then grow and collide with one another, producing gravitational waves by a number of mechanisms---the bubble collisions we study here, and the sound waves considered in Ref.~\cite{Afzal_2023}'s \texttt{PT-SOUND} model, but also turbulence~\cite{SciPostPhysLectNotes.24}. Eventually, the universe is everywhere in the true vacuum, and thus the epoch of GW production is concentrated around the \emph{percolation temperature}, $T_*$, which influences the spectrum's peak frequency as $f_b\propto T_*$. The other physical parameters are $\alpha_*$, now the ratio of energy released in the transition to energy density in radiation at the time of the transition, but which still affects the spectrum's height; and $H_*R_*$, the average bubble separation at $T_*$ in units of the Hubble radius, and which affects both the peak height and the frequency as $f_b\propto 1/(H_*R_*)$.

As before, we have the geometric parameters $a$, $b$, and $c$. All three of these parameters depend on the details of the phase-transition potential, the growth and collisions of bubbles, and what GW production mechanisms are considered (e.g., sound-wave-driven GW production predicts $b=3$, while different approaches to turbulence give values from $5/3$ to $7/2$~\cite{SciPostPhysLectNotes.24}). Even bubble-collision-driven GWs, as concern us here, lead to a range of possible $b$ values, depending on, e.g., the wall thickness~\cite{Cutting:2020nla,Lewicki:2020azd}. We will take $b=1.5$ as a simulation-derived value~\cite{Cutting:2018tjt} in our phase transition runs. We set both $a$ and $c$ to be $2$, which are just the midpoints of the (uniform) prior ranges taken in Ref.~\cite{Afzal_2023}, which were themselves chosen to capture a range of values considered in the literature. Thus $2$ is somewhat arbitrary, but it does raise an important point about $a$ and $c$: they affect the height of the GWB in the tails. With fixed $b=1.5$, ranging $a,c$ over the full prior volume produces a difference in heights of a factor $\approx 10$, with $(a,c)=(2,2)$ sitting near the middle of the range. 

\subsection{Detector sensitivity}


In general, the noise sensitivity curve for a gravitational-wave detector is 
\begin{equation}
  S_\text{noise}(f) = \frac{P_\text{noise}(f)}{\mathcal{R}(f)}\,,
\end{equation}
where $P_\text{noise}(f)$ is the power spectral density (PSD) of the detector noise and $\mathcal{R}(f)$ is the detector's response function, which relates the incident gravitational waves to the detector response. With the PSD and response function as published by a detector collaboration, or following a general recipe as outlined in, e.g., Ref.~\cite{Schmitz:2020syl}, one can construct the sensitivity for any detector. For this work we specialize to the Laser Interferometer Space Antenna (LISA).

We characterize the LISA noise model with two parameters, $A$ and $P$, which control the amplitude of noise from the test-mass acceleration and optical metrology system (OMS), respectively. The latter dominates at high frequencies and the former at low frequencies, and their PSD functional forms are given by~\cite{Robson:2018ifk}
\begin{subequations}\begin{align}
  P_\text{acc}(f;A) &= A^2\left[1+\left(\frac{0.4\,\text{mHz}}{f}\right)^2\right]\left[1+\left(\frac{f}{8\,\text{mHz}}\right)^4\right]\,\text{fm}^2\text{s}^{-4}\,\text{Hz}^{-1}\,,\\
  P_\text{OMS}(f;P) &= P^2\left[1+\left(\frac{2\,\text{mHz}}{f}\right)^4\right]\,\text{pm}^2\text{Hz}^{-1}\,.
\end{align}\end{subequations}
The total noise PSD is then
\begin{equation}
  P_\text{LISA}(f;A,P) = \frac{1}{L^2}\left\{P_\text{OMS}(f;P)+\frac{2}{(2\pi f)^4}\left[1+\cos^2\left(\frac{f}{f_*}\right)\right]P_\text{acc}(f;A)\right\}\,,
\end{equation}
where $L\approx 2.5\,\text{Gm}$ and $f_*\approx 19\,\text{mHz}$ are the LISA detector arm length and transfer frequency, respectively.

The signal response function has no closed-form analytic expression, but does have an integral representation~\cite{Larson:1999we} which depends on the detector's size and geometry. The general form is that of a low-pass filter with oscillatory behavior in the high-frequency dropoff. A common approximation is to smooth out this oscillatory behavior and fit $\mathcal{R}(f)\approx 0.6/(1+0.54(f/f_*)^2)$, but since the cost of performing the integrals to obtain the full expression is one-time, we calculate $\mathcal{R}(f)$ via the integral representation and store the result in data tables.

Thus, we have a means to generate $S_\text{LISA}$ for the X channel response, though as we'll be combining the new-physics signals and the detector sensitivity shortly, what we'll actually calculate is $\Omega_\text{LISA}(f;A,P)$, following Eq.~(\ref{eqn:Omega}).

We should note in closing that the two-parameter noise model we're using here is a very simple one. In actuality, LISA's noise model is described by twelve independent noise components (six acceleration and six metrology contributions), each of which would have to either be reconstructed separately when performing parameter estimation or fixed under some justification. However, the simple model adopted here is in general use within the LISA Consortium, and so for our purposes it works well. Just as a different detector's noise model can be swapped out in our approach, a more advanced noise model could be substituted, should it become available.

\subsection{Parameter estimation}


With a model for a GWB and the detector sensitivity curve, we can construct a mock dataset by combining the two and adding some random noise on a by-frequency basis. Then, we use Markov chain Monte Carlo techniques to estimate the posterior distribution.

Our approach to parameter estimation will follow the procedure outlined in work done within the LISA Cosmology Working Group (CosWG)~\cite{Caprini:2019pxz,Flauger:2020qyi} and used within LISA CosWG projects as the \texttt{SGWBinner} package~\cite{Blanco-Pillado:2024aca,LISACosmologyWorkingGroup:2024hsc,Caprini:2024hue}. However, our implementation is distinct from \texttt{SGWBinner}, as it is not (at time of performance) a public code, and as the use of data-informed priors requires some additional frontend capabilities. For an MCMC sampler, we use \texttt{emcee}~\cite{Foreman_Mackey_2013}. Before expanding on these details, let's discuss how we assemble our informed priors.

\subsubsection{Priors}

There are two sets of priors to consider: priors on the new-physics signal model's physical parameters, and priors on the LISA noise parameters. For the latter, following Ref.~\cite{Caprini:2019pxz}, we assume them to be Gaussian-distributed, with means $\mu_A=3$ and $\mu_P=15$ and with $\sigma=0.2\mu$ for both.

For the former, there are three possible priors: na\"ive, PTA-informed assuming no supermassive black-hole binary (SMBHB) signal was present in the data, and PTA-informed assuming an SMBHB signal was present in the data.

In the case of na\"ive priors, we use the same prior distributions and ranges as Ref.~\cite{Afzal_2023}. For physical parameters, this typically means uniform distributions in the logarithm of the parameter; the relevant ranges are given in Table~\ref{tbl:naive}. 
\begin{table}
  \begin{tabular}{ccc}
    \textbf{Model} & \textbf{Parameter} & \textbf{Range}\\\hline\hline
    Cosmic strings & $\log_{10}(G\mu)$ & $[-14,-6]$\\\hline
    Domain walls & $\log_{10}(T_*/\text{GeV})$ & $[-4,4]$\\
                 & $\log_{10}(\alpha_*)$ & $[-3,0]$\\\hline
    Phase transitions & $\log_{10}(T_*/\text{GeV})$ & $[-4,4]$\\
                      & $\log_{10}(\alpha_*)$ & $[-2,1]$\\
                      & $\log_{10}(H_*R_*)$ & $[-3,0]$\\\hline
  \end{tabular}
  \caption{The parameter ranges for the three new-physics models considered.}\label{tbl:naive}
\end{table}

For PTA-informed priors, we make use of the MCMC chains published by NANOGrav~\cite{NP-chains} and used in the analyses of Ref.~\cite{Afzal_2023}. The core idea is that these analyses have produced posterior distributions for all parameters of all models, informed by actual data. These posteriors therefore serve as priors for further searches, \emph{if} you believe that NANOGrav saw evidence for the signal in question in the fifteen-year dataset. So we'll use the chains to reconstruct the posterior distributions, then save them and treat them as the prior distributions in our parameter estimation pipeline.

In the published dataset, each model has one file for a run done where that model's GWB was assumed to be the only GWB source, and one file for a run done where that model's GWB was superimposed with a simple power-law signal representing the GWB from SMBHBs. Each file contains the full MCMC chains (with burn-in removed) for all the model parameters. The first file forms the basis of our PTA priors, and the second file forms the basis of our PTA+BHB priors.

From these MCMC chains, we construct the priors by taking the following steps for each model and each file:
\begin{enumerate}
  \item Load the chains, calculate the correlation lengths for each chain, and thin the chains by the shortest correlation length.
  \item Construct a joint distribution, $p(\vec\theta)$, in the physical parameters using kernel density estimation.\footnote{We use \texttt{scipy.stats.gaussian\_kde} with default settings, but with a hard-edge correction that re-weights points near the edge based on the fraction of the smoothing kernel which lies inside the prior region.}
  \item Evaluate $p(\vec\theta)$ on a dense grid covering the full parameter space, defined as a cube with edge lengths given in Table~\ref{tbl:naive}. We choose 101 equally linearly spaced points along all edges.
  \item Save the grid points and evaluated probabilities to a file. Later, these data can be loaded and $p(\vec\theta)$ reconstructed using linear interpolation.
\end{enumerate}
The thinning of the chains and the pre-calculation of $p(\vec\theta)$, rather than building and evaluating the estimated distribution on the fly, are both time-saving strategies. The full chains have three to four million steps; a single evaluation of a Gaussian KDE function built from the full chains takes something on the order of a minute on our hardware, and many thousands of evaluations are needed for a single run of parameter estimation. Thinning by the (smallest) correlation length should discard minimal information. Even the thinned chains are several thousand steps long; in multiple dimensions, a single evaluation still takes a few seconds. We choose to pay this cost up-front and rely on interpolation for a speedier code.

Thus we have numerical, PTA-informed priors to feed into our parameter estimation routine.

Finally, a discussion on geometric parameters---the $a,b,c$ used for the domain wall and FOPT GWBs. In Sec.~\ref{ssec:np-models}, we assumed fixed values in all cases, based on simulation, theory, and prior works. So in the procedure we describe above for constructing informed priors, we do not include the information about geometric parameters, and indeed do not reconstruct the geometric parameters in any of our runs. Our rationale proceeds as follows.

Firstly, we note that none of the geometric parameters were particularly well-constrained by the NANOGrav data, and so the information gain over using uniform priors is marginal. Moreover, the particular values of $a$ and $c$ are not especially relevant for the shape of the signal in the LISA band: $a$ controls the rising-edge slope, which LISA can't see, and $c$ sets the ``peak width'' (sometimes, ``peak softness''), the rounding effect of which doesn't extend into the LISA window.

Thus, the only geometric parameter we might be particularly interested in is $b$. But as mentioned above, using the NANOGrav data for $b$ doesn't greatly improve our knowledge of preferred values---the BE values for $b$ in the \texttt{DW-SM} and \texttt{PT-BUBBLE} are effectively in the middle of their (flat) prior ranges, and the edges of the prior ranges are within $2\sigma$ of those values.\footnote{This isn't surprising; the PTA data preferred a rising slope in the nanohertz region, thus placing a BPL peak at frequencies above NANOGrav's maximum sensitivity, and placing the falling edge outside of the range probed.} Thus, we select values for $b$ motivated by theory or simulation, as given in Sec.~\ref{ssec:np-models}.

Finally, we note that choosing specific geometric parameters---which were left free in the original MCMC runs~\cite{Afzal_2023}---means that properly we should be constructing the \emph{conditional} distributions for all physical parameters. However, as the geometric parameters were uninformative, distributions conditioned on specific geometric parameters versus distributions marginalized over the geometric parameters are much the same.

\subsubsection{Implementation}

Our parameter-estimation routine runs as follows.

The routine's inputs specify the new physics model, the noise and signal parameter values for the injected signal, and the prior type to use; uniform and Gaussian work for na\"ive priors, and both PTA and PTA+BHB are supported. Any parameter can be set to ``fixed'', meaning that it is not estimated as part of the following process and is kept at the injected value throughout. This is how we keep the geometric parameters for the walls and bubbles models at the constant values discussed in Sec.~\ref{ssec:np-models}. We can also specify details about the MCMC routine; for our work, we use 32 walkers and either 10,000 steps (strings) or 30,000 steps (domain walls, phase transitions).

As part of \texttt{emcee}'s basic functionality, we can check the mean acceptance fraction and correlation lengths for all of our runs; the former all fall within a range of $0.32$ to $0.56$ across all runs, and our correlation lengths range from $\approx 1/67$ to $\approx 1/610$ of the chain lengths, depending on the model and parameter in question. Thus we believe our chains to be well-converged.\footnote{We also save the trace plots for all of our chains and subject them to an ``eye test''.}

We may also specify the following:
\begin{itemize}
  \item The minimum and maximum frequencies for which we'll generate data, as well as a midpoint frequency. We generate data linearly over the entire frequency range, but then bin it logarithmically from the midpoint frequency to the maximum frequency in order to speed up computations. This is the ``coarse-graining'' of Ref.~\cite{Flauger:2020qyi}, and following their recommendations for $f_\text{mid}=1\,\text{mHz}$, we go from $\sim 500,000$ linearly-spaced data points to $\sim 2000$ coarse-grained data points, split about half-and-half between $[f_\text{min},f_\text{mid}]$ and $(f_\text{mid},f_\text{max}]$. For all results reported in this work, we set the frequency range to $[f_\text{min},f_\text{max}]=[30\,\mu\text{Hz},0.5\,\text{Hz}]$, based on LISA Pathfinder characterizations of where the noise will be well-controlled~\cite{Armano:2018kix}.
  \item The observational timespan for LISA, $T_\text{obs}$, and its efficiency, $q$ (ratio of detector uptime to observational timespan). Thus the effective timespan is $T_\text{eff}=qT_\text{obs}$. This affects the integrated sensitivity of the detector and thus our ability to recover quieter signals, especially in the case of bubbles. We always choose a four-year observational timespan and 100\% efficiency, consistent with LISA publications~\cite{Caprini:2024hue,Blanco-Pillado:2024aca,LISACosmologyWorkingGroup:2024hsc}.
  \item The cadence of observations for LISA, $T_\text{cad}$, or ``seconds of uninterrupted data stream''. This is the last ingredient for determining the sensitivity; roughly, our number of independent datasets is equal to $N_\text{data}=\lfloor T_\text{eff}/T_\text{cad}\rfloor$. We always choose $T_\text{cad}=10^6\,\text{s}\approx 11.57\,\text{days}$, giving $N_\text{data}=126$. The number of datasets is used to determine the standard deviation of the data frequencywise, which is then fed into the likelihood function of the MCMC.
\end{itemize}

Our data-generation step then follows Sec.~3.2 of Ref.~\cite{Caprini:2019pxz}, and in particular Eq.~(3.9), which simulates noise in the data by drawing the signal and noise values from a Gaussian distribution, centered on their true value and with standard deviation equal to that true value, then adding them together. (Note that this generation is done on all of the frequencies; the logarithmic binning happens after.) Once the data are generated, we perform standard parameter-estimation using \texttt{emcee}, where the template we're fitting to the data is the same as the template used in the data-generation step; one noteworthy advancement of Ref.~\cite{Flauger:2020qyi} which we also use is an approximation to the Whittle likelihood, being
\begin{equation}
  \ln\mathcal{L}^\text{Whittle}(R|D) \approx \frac 13\ln\mathcal{L}^\text{G}(R|D)+\frac 23\ln\mathcal{L}^\text{LN}(R|D)\,,
\end{equation}
where $\mathcal{L}^\text{G}$ is the usual Gaussian likelihood and $\mathcal{L}^\text{LN}$ is the log-normal likelihood. This approximation's next-to-leading terms are proportional to the fourth power of $(D-R)/R$. The inclusion of the log-normal term better captures the asymmetry in the distribution of the data.

Finally, we save the chains for further processing.

Note in closing that the LISA band is expected to be swamped by noise from (astrophysical) foreground signals. These foregrounds come from compact mergers in our own galaxy (stellar-origin black holes as well as white dwarfs) and other galaxies (mostly white dwarfs), as well as extreme mass-ratio inspirals (EMRIs) and massive black hole binaries~\cite{Regimbau:2011rp,Perego:2025bif,Korol:2021pun,Babak:2023lro,2023PhRvD.108j3039P}. We do not include any such foregrounds for this study, considering instead a (somewhat fantastical) scenario where these signals can be subtracted out. Practically, the inclusion of foregrounds degrades the precision of any reconstruction~\cite{Dimitriou:2026agw}, but should not affect the ability to break degeneracies so long as the new-physics signal is above or comparable to the foreground noise.

\section{Results}\label{sec:results}

For each of our three new-physics models, we report on three sets of injected parameters. The first set is always taken using the Bayes estimator (BE) values for parameters; the second set, the BE values plus or minus one standard deviation thereof; and the third set, the BE values plus or minus two standard deviations thereof. These values are reported for all models in Table~\ref{tbl:injected-values}.\footnote{See Ref.~\cite{Afzal_2023}, App.~A, for a discussion of the Bayes estimator construction, and Table~4 (ibid.) for BE values.}
\begin{table}
  \begin{tabular}{ccccc}
    \textbf{Model} & \textbf{Parameter} & \textbf{BE} & \textbf{S1} & \textbf{S2} \\\hline\hline
    Cosmic strings & $\log_{10}(G\mu)$ & $-11.34$ & $-12.57$ & $-13.80$ \\\hline
    Domain walls & $\log_{10}(T_*/\text{GeV})$ & $-0.65$ & $-0.16$ & $0.33$ \\
                 & $\log_{10}(\alpha_*)$ & $-0.87$ & $-0.55$ & $-0.23$ \\\hline
    Phase transitions & $\log_{10}(T_*/\text{GeV})$ & $-0.71$ & $-0.01$ & $0.69$ \\
                      & $\log_{10}(\alpha_*)$ & $-0.23$ & $0.28$ & $0.79$ \\
                      & $\log_{10}(H_*R_*)$ & $-0.47$ & $-0.86$ & $-1.25$ \\\hline
  \end{tabular}
  \caption{The injected parameter sets for the three new-physics models considered, at the Bayes estimator (BE) values, the same plus or minus one BE standard deviation (S1), and the same plus or minus two BE standard deviations (S2). These values are all given for the results obtained in Ref.~\cite{Afzal_2023} when assuming both the new-physics signal and SMBHBs are present.}\label{tbl:injected-values}
\end{table}
Note that we always add the BE standard deviation to the $T_*$ and $\alpha_*$ parameters when constructing the S1 and S2 parameter-sets, leading to higher-amplitude signals, for domain walls and phase transitions. We always subtract the BE standard deviation when doing the same for $G\mu$ and $H_*R_*$, leading to lower-amplitude signals for cosmic strings and counteracting some of the amplitude gain from $T_*$ and $\alpha_*$ for phase transitions. (The subtraction is a necessity, as addition for these parameters would take us out of the range for which we have informative data.)

We will refer to these three sets as the BE, S1, and S2 injected parameter value sets for brevity. We use these sets of values as representative of signals which are ``most likely'' to explain the NANOGrav data, ``marginally likely'', and ``unlikely'', respectively. Note that all of our estimations and statistics are done in the logarithmic parameter space.

For each new physics model and each parameter value set, we perform two reconstructions: one with na\"ive priors, and one with PTA+BHB priors. This is done 1) out of our belief that there probably is an SMBHB signal at nanohertz frequencies, and 2) because the PTA priors cover a smaller range of parameter-space compared to the PTA+BHB priors---i.e., they do not span the full ranges given in Table~\ref{tbl:naive}. So using the PTA+BHB priors reflects reality more accurately and allows for a more comprehensive scan of the parameter-space, including regions well outside the most-likely probability mass.

All reconstructions were repeated ten times to check consistency of results. When evaluating our reconstructions, we use two kinds of statistics: one to measure how well the injected parameter values were recovered; and one to measure how much information was gained during the run.

We use two statistics of the first kind. The first is the \emph{credible level}, $\gamma$, of the injected values with respect to the posterior distribution, defined as the probability mass of the smallest high-density region of the posterior which contains the injected value. Or, given a posterior distribution $P(\vec\theta)$,
\begin{equation}
  \gamma = \int_{\mathcal{Y}(\vec\theta)}P(\vec\theta')\,d\vec\theta'\,,\qquad \mathcal{Y}(\vec\theta)\equiv \{P(\vec\theta) \geq P(\vec\theta_\text{inj})\}\,.
\end{equation}
This statistic is connected to the idea of credible regions in that if the injected value has a credible level of $\gamma$, then it sits at the boundary of the $\gamma$-credible region. E.g., $\gamma=0$ means the injected value is exactly at the mode of the posterior, and so lower $\gamma$ indicate better recovery. We report on the mean $\gamma$ in each case.

The second statistic is the \emph{bias},
\begin{equation}
  \hat b = \left\langle\vec m\right\rangle - \vec\theta_\text{inj}\,,
\end{equation}
where $\vec m$ is the recovered median value of each reconstruction.

We report on the credible levels and biases of our results in Table~\ref{tbl:cred-bias}.
\begin{table}
  \begin{tabular}{ccccc}
    \textbf{Model} & \textbf{Statistic} & \textbf{BE} & \textbf{S1} & \textbf{S2} \\\hline\hline
    Cosmic strings & $\gamma$ & $0.171\pm0.0535$ & $0.113\pm 0.0465$ & $0.120\pm 0.0631$ \\
                   & $\hat b$ & $-9.98\cdot 10^{-3}$ & $-9.15\cdot 10^{-3}$ & $1.00\cdot 10^{-2}$ \\\hline
    Domain walls & $\gamma$ & $0.132 \pm 0.00918$ & $ 0.510\pm 0.00846$ & $0.713\pm 0.0170$ \\
                 & $\hat b$ & $(-0.123,-0.0512)$ & $(-0.178,0.0533)$ & $(-0.259,0.123)$ \\\hline
    Phase transitions & $\gamma$ & $0.457 \pm 0.0259$ & $0.997\pm 0.00650$ & $1.000^*$ \\
                      & $\hat b$ & $(-0.0999,0.486,0.0372)$ & $(-0.806,-0.0159,0.425)$ & $(-1.51,-0.528,0.817)$ \\\hline
  \end{tabular}
  \caption{The credible levels $\gamma$ and biases $\hat b$ for the informed-priors reconstructions. For the biases, the parameter order is the same as in Table~\ref{tbl:injected-values}. These results are averaged over ten realizations. Note that the credible level for the phase transition S2 injection should be interpreted as the posterior having no consistency with the injected value.}\label{tbl:cred-bias}
\end{table}
We defer discussion of each result to the appropriate subsection below. Note that these statistics are calculated only on the physical parameters of the models; that is, the LISA noise parameters $A,P$ are not included.

Our statistics of the second kind, or information-gain statistics, are the Kullback--Leibler divergence and the effective ratio of prior to posterior radius, which we report on in more detail in Appendix~\ref{app:prior-posterior}. 

In the following sections, plots illustrate single representative results. When we discuss $1\sigma$ or $2\sigma$ in reference to two-dimensional contours, keep in mind that these correspond to $0.393$ and $0.865$, respectively, per \texttt{corner}'s default settings. We suppress the $A,P$ distributions on all of our corner plots, as they are consistently recovered with high accuracy across all models and parameter-sets; still, $A$ and $P$ are always kept as free parameters for all reconstructions. For an example of the corner plots including noise, as well as a discussion of noise-parameter statistics, see App~\ref{app:plots-with-noise}. 

\subsection{Loud signals, non-degenerate parameters: stable cosmic strings}

Let us begin with what turns out to be the least interesting case: stable cosmic strings. ``Least interesting'' is, of course, in the context of this work; as it turns out, using PTA information or not doesn't meaningfully change the quality of reconstruction of a cosmic string signal in LISA for the conditions we studied.

\begin{figure}
  \centering
  \begin{subfigure}[b]{0.55\textwidth}
    \centering
    \includegraphics[width=\textwidth]{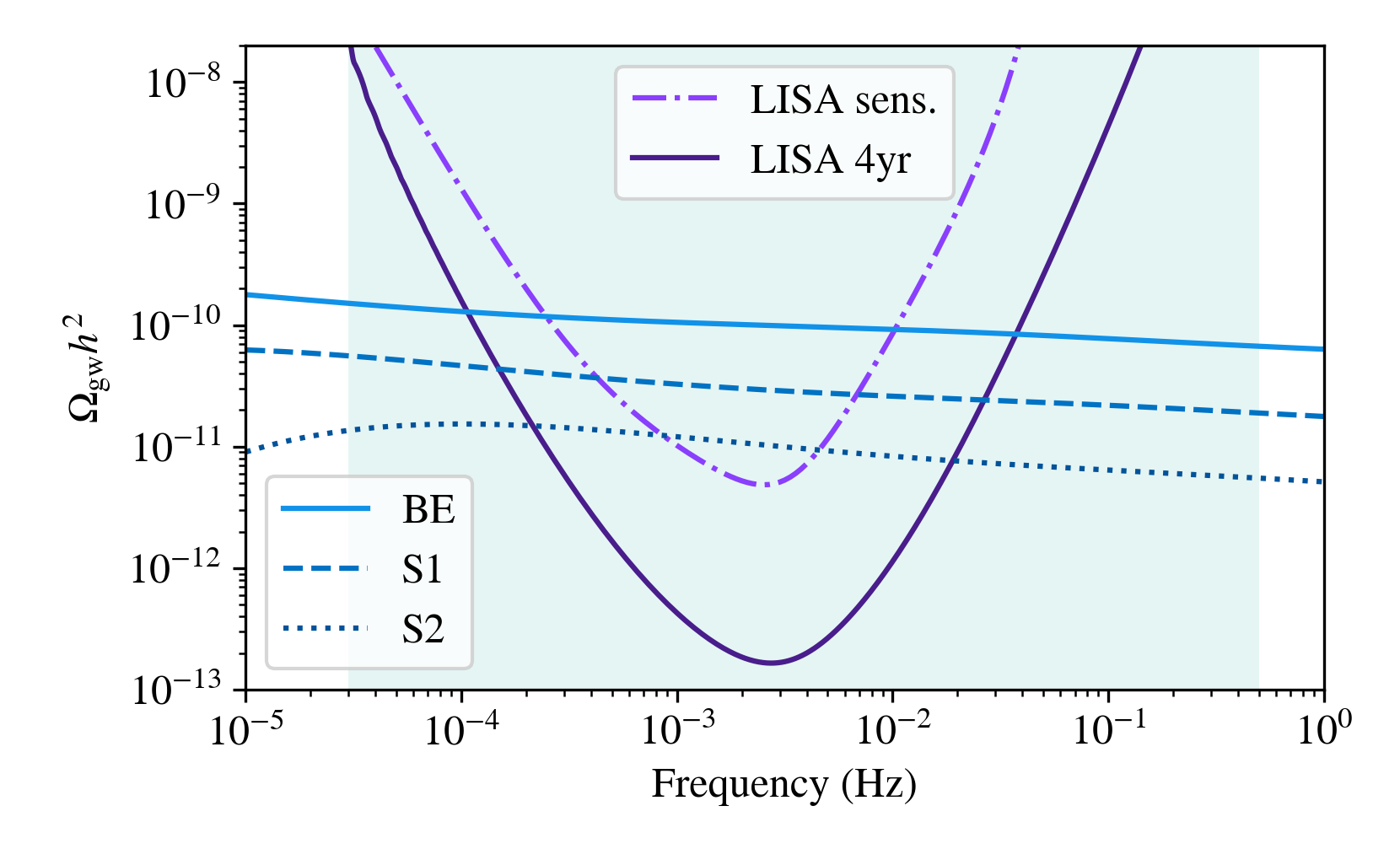}
    \caption{Compared to the LISA sensitivity and 4-yr PLIS curves.}
  \end{subfigure}%
  \hfill
  \begin{subfigure}[b]{0.45\textwidth}
    \includegraphics[width=\textwidth]{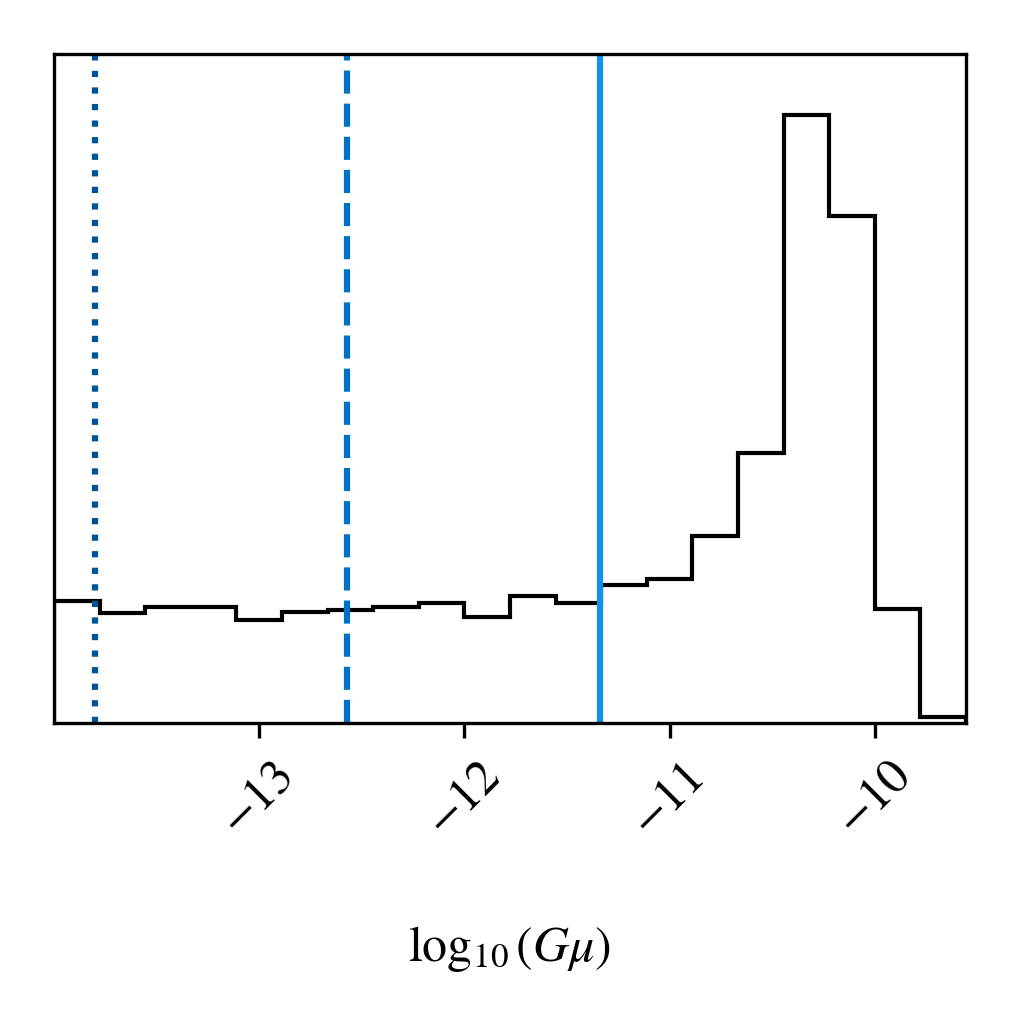}
    \caption{Locations in the prior distribution.}
  \end{subfigure}
  \caption{The injected parameter sets for cosmic strings.}\label{fig:stable-n-injected}
\end{figure}

The cosmic string tensions accessible to NANOGrav are at the upper limit of the permitted parameter-space---indeed, in most settings, it's PTA non-observations that constrain cosmic string tensions from above. Thus the most-likely tensions, per the priors, are signals which are very loud in LISA, with signal-to-noise ratios (SNRs) on the order of hundreds to thousands. Combined with this string model depending only on a single parameter---the tension---and we have a case where recovery is simple for na\"ive as well as informed priors. The string GWB compared to the LISA sensitivity and four-year power-law integrated sensitivity (PLIS) can be found in Fig.~\ref{fig:stable-n-injected}, along with a comparison of where the BE, S1, and S2 parameter-sets lie in the prior space.
The BE value is far from the maximum-posterior value because of the length of the flat, low-$G\mu$ tail, where strings are negligible and the signal is well-explained by SMBHBs alone.

\begin{figure}
  \centering
  \begin{subfigure}[b]{0.33\textwidth}
    \centering
    \includegraphics[width=\textwidth]{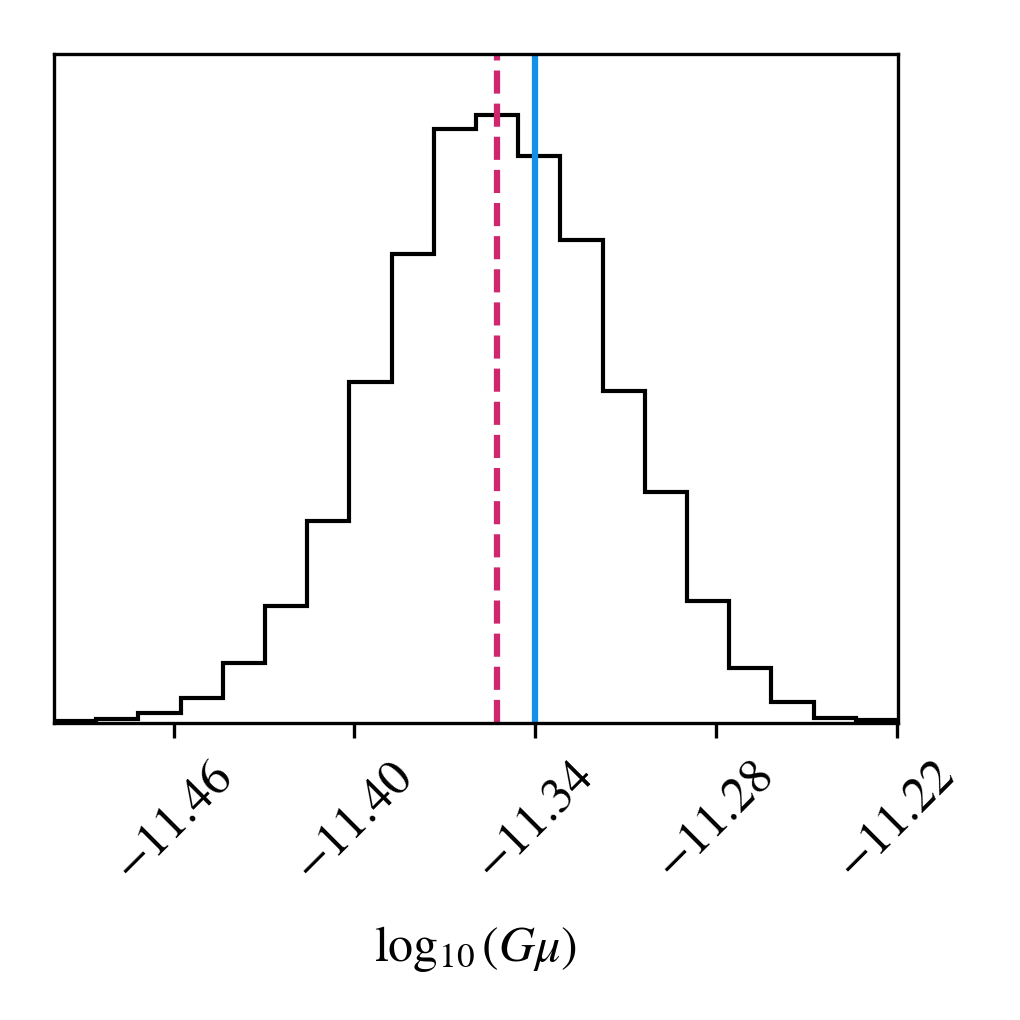}
    \caption{BE case, na\"ive priors.}\label{fig:corner-stable-n-BE-naive-noiseless}
  \end{subfigure}%
  \begin{subfigure}[b]{0.33\textwidth}
    \centering
    \includegraphics[width=\textwidth]{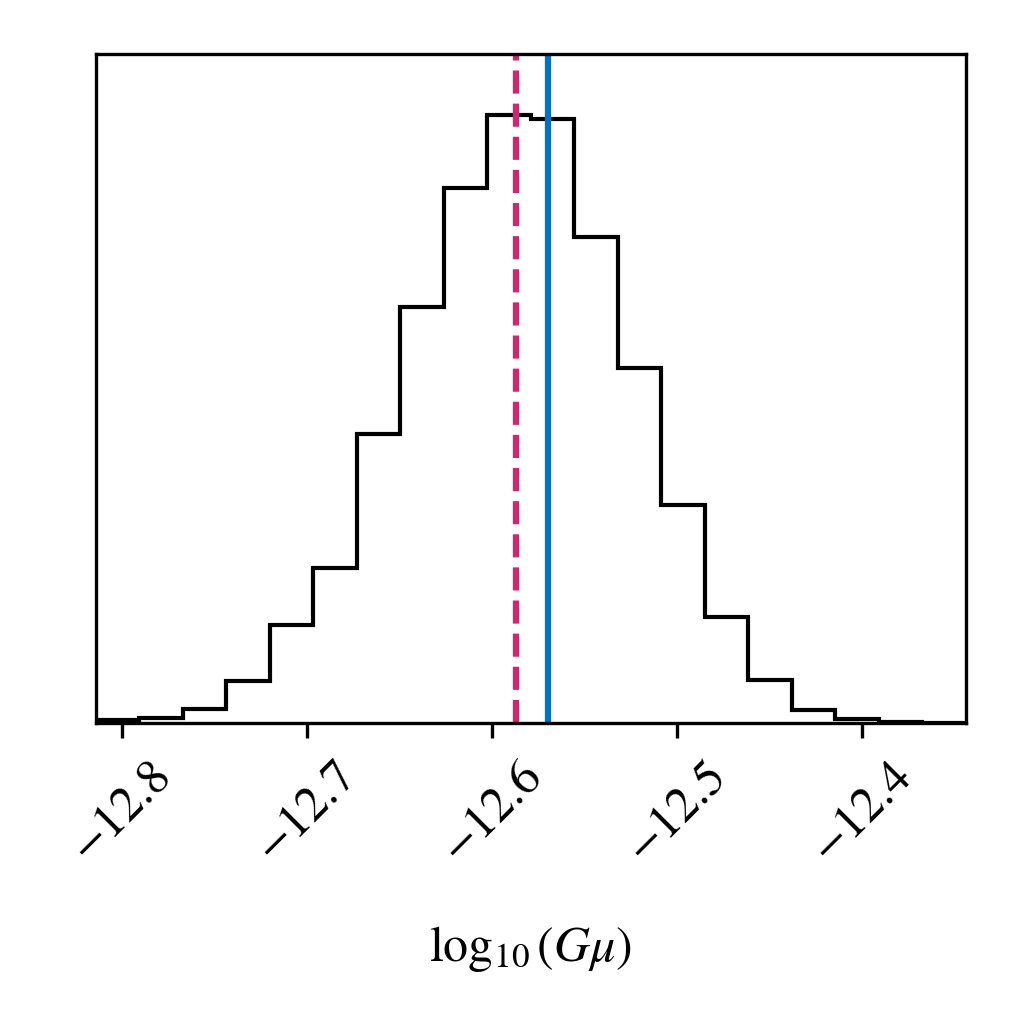}
    \caption{S1 case, na\"ive priors.}
  \end{subfigure}%
  \begin{subfigure}[b]{0.33\textwidth}
    \centering
    \includegraphics[width=\textwidth]{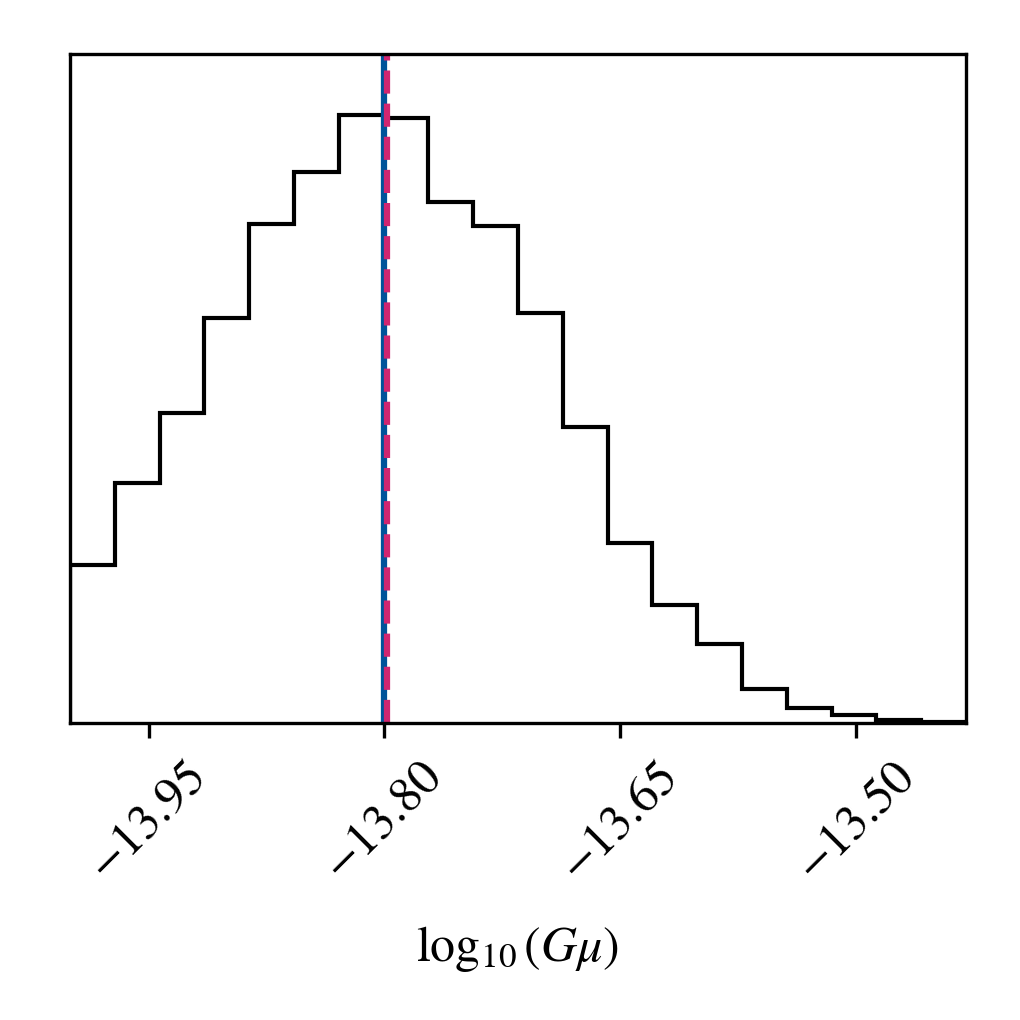}
    \caption{S2 case, na\"ive priors.}
  \end{subfigure}
  
  \begin{subfigure}[b]{0.33\textwidth}
    \centering
    \includegraphics[width=\textwidth]{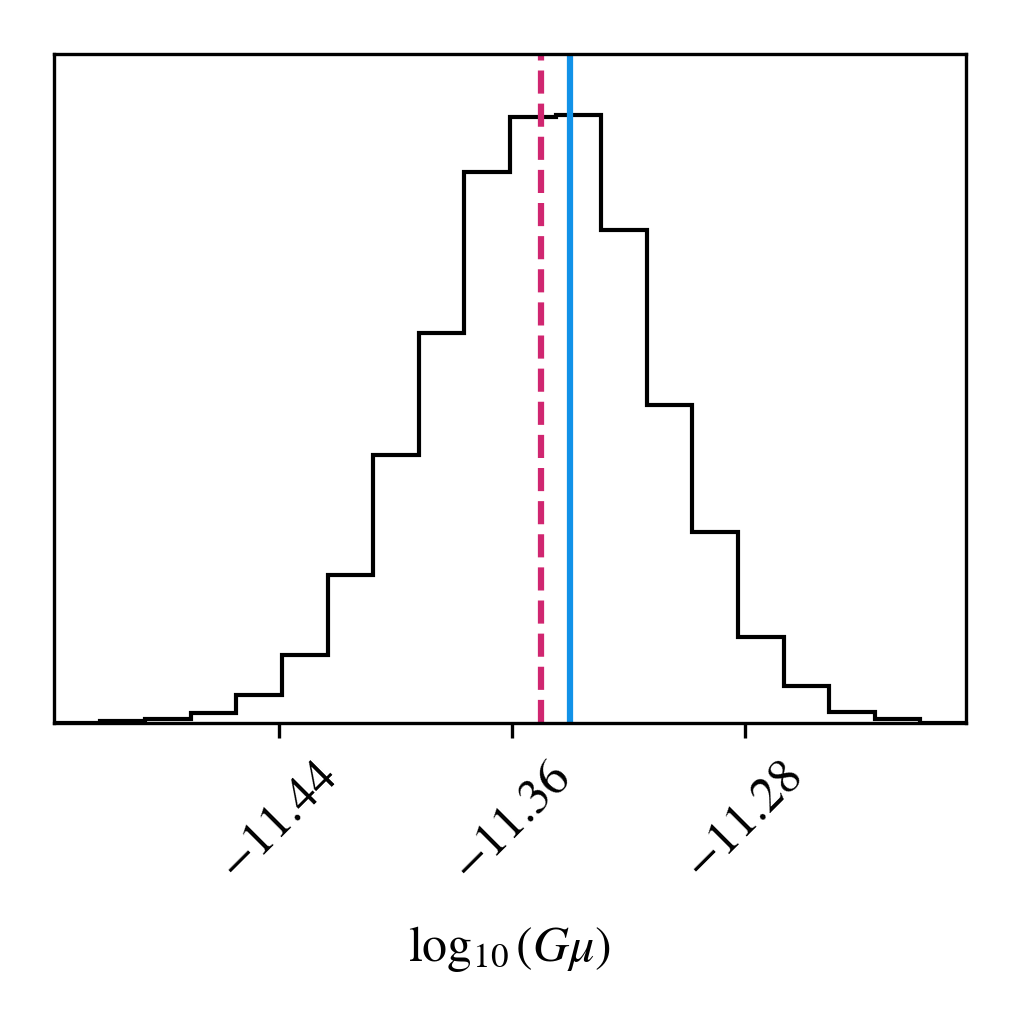}
    \caption{BE case, informed priors.}
  \end{subfigure}%
  \begin{subfigure}[b]{0.33\textwidth}
    \centering
    \includegraphics[width=\textwidth]{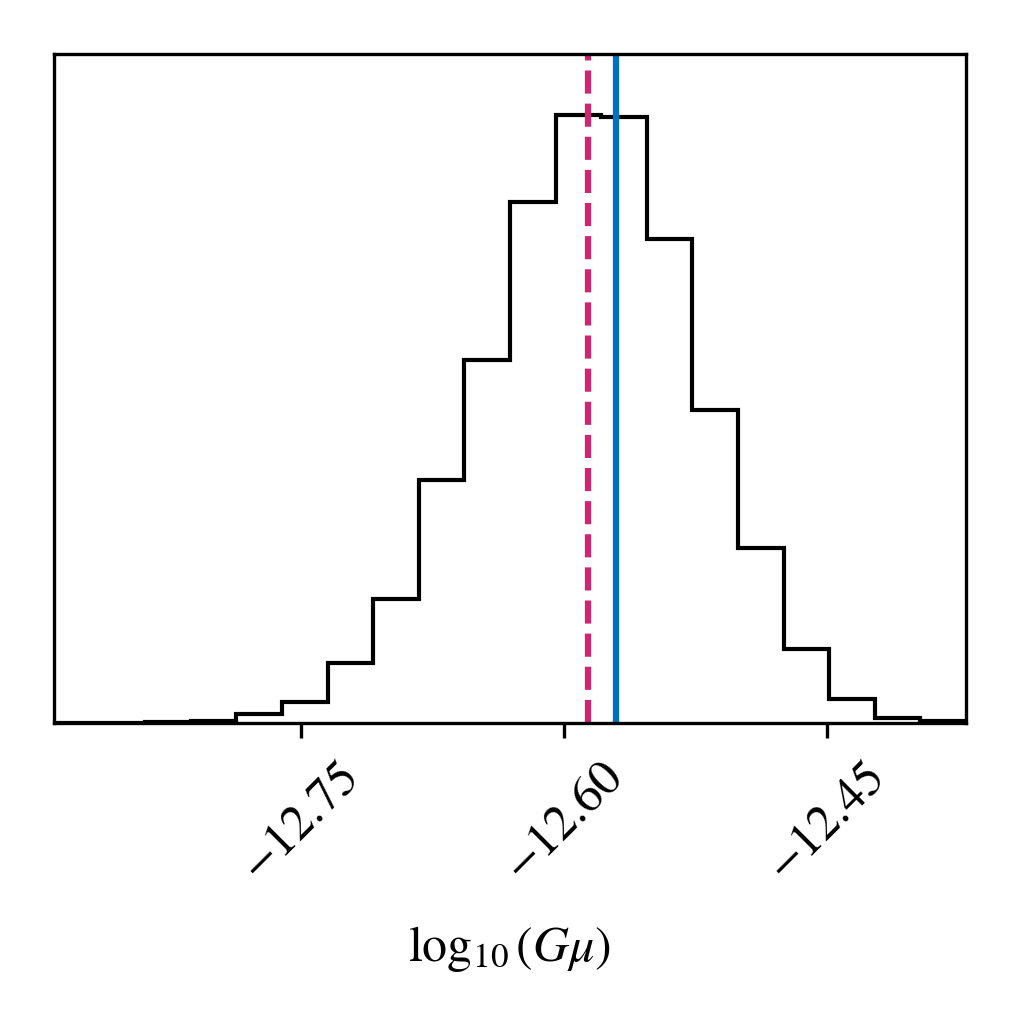}
    \caption{S1 case, informed priors.}
  \end{subfigure}%
  \begin{subfigure}[b]{0.33\textwidth}
    \centering
    \includegraphics[width=\textwidth]{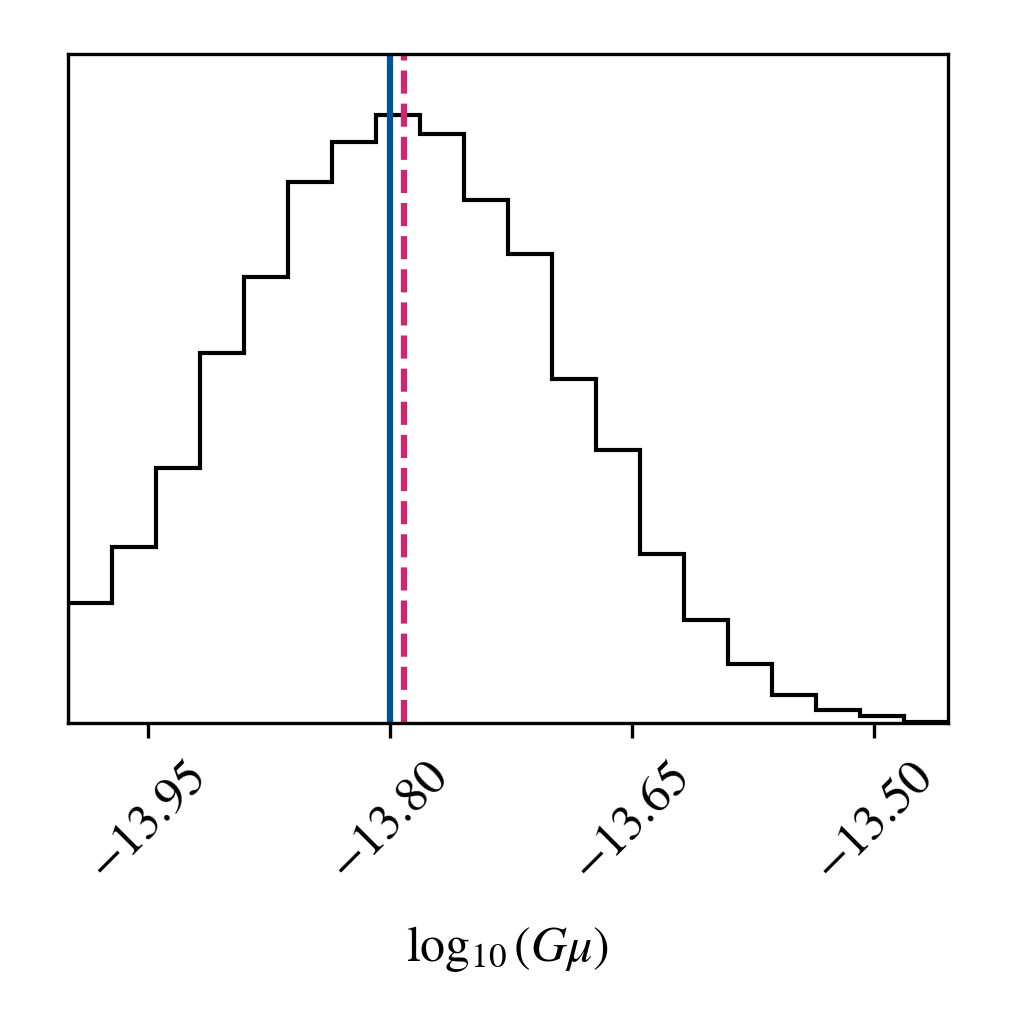}
    \caption{S2 case, informed priors.}
  \end{subfigure}
  \caption{Parameter estimation for the stable cosmic string model.}\label{fig:corner-stable-n-all}
\end{figure}

The results of parameter estimation for the BE, S1, and S2 parameter-set injections can be found in Fig.~\ref{fig:corner-stable-n-all}. The same color scheme as in Fig.~\ref{fig:stable-n-injected} indicates the injected parameter values for the BE, S1, and S2 cases; the dashed magenta line in all plots indicates the mean of the posterior distribution.
The accuracy and precision of the reconstruction in the na\"ive and informed priors are comparable in all cases. The credible levels are at most $0.171$. 
The biases are all at about the same scale. The precision degrades mildly in the S1 and S2 cases, with lower $G\mu$, consistent with expectations as the SNR decreases.


Another way to understand the cosmic string results, especially for the S1 and S2 cases, is that so far below the most-likely values, the priors are effectively na\"ive, in that Fig.~\ref{fig:stable-n-injected} tends towards a flat curve at low tensions. This will become more evident for GWBs with degenerate parameters or which are below the noise floor, as we will see for the walls and bubbles cases below.

\subsection{Degenerate parameters: domain walls}

\begin{figure}[h]
  \centering
  \begin{subfigure}[b]{0.50\textwidth}
    \centering
    \includegraphics[width=\textwidth]{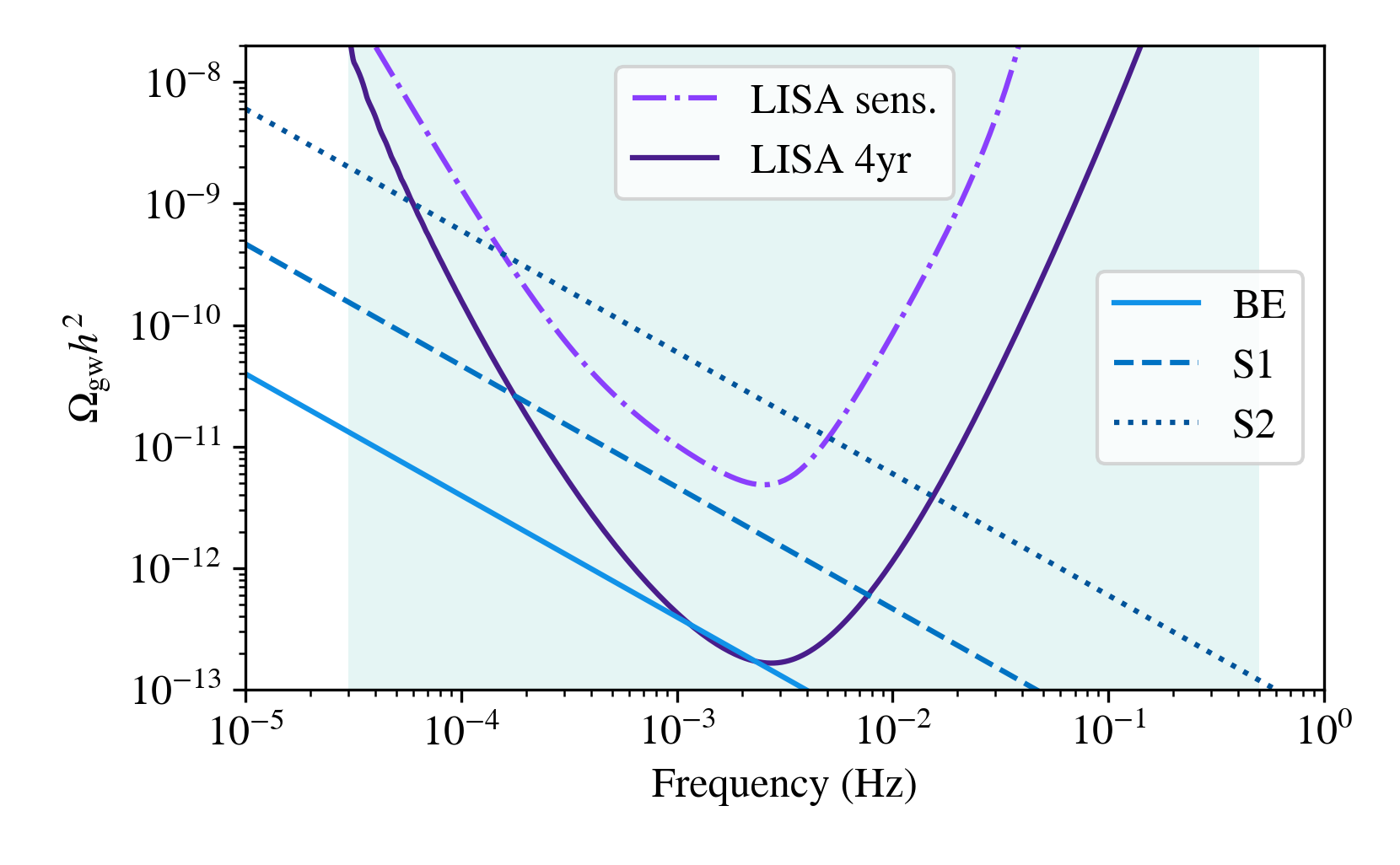}
    \caption{Compared to the LISA sensitivity and 4-yr PLIS curves.}
  \end{subfigure}%
  \hfill
  \begin{subfigure}[b]{0.50\textwidth}
    \includegraphics[width=\textwidth]{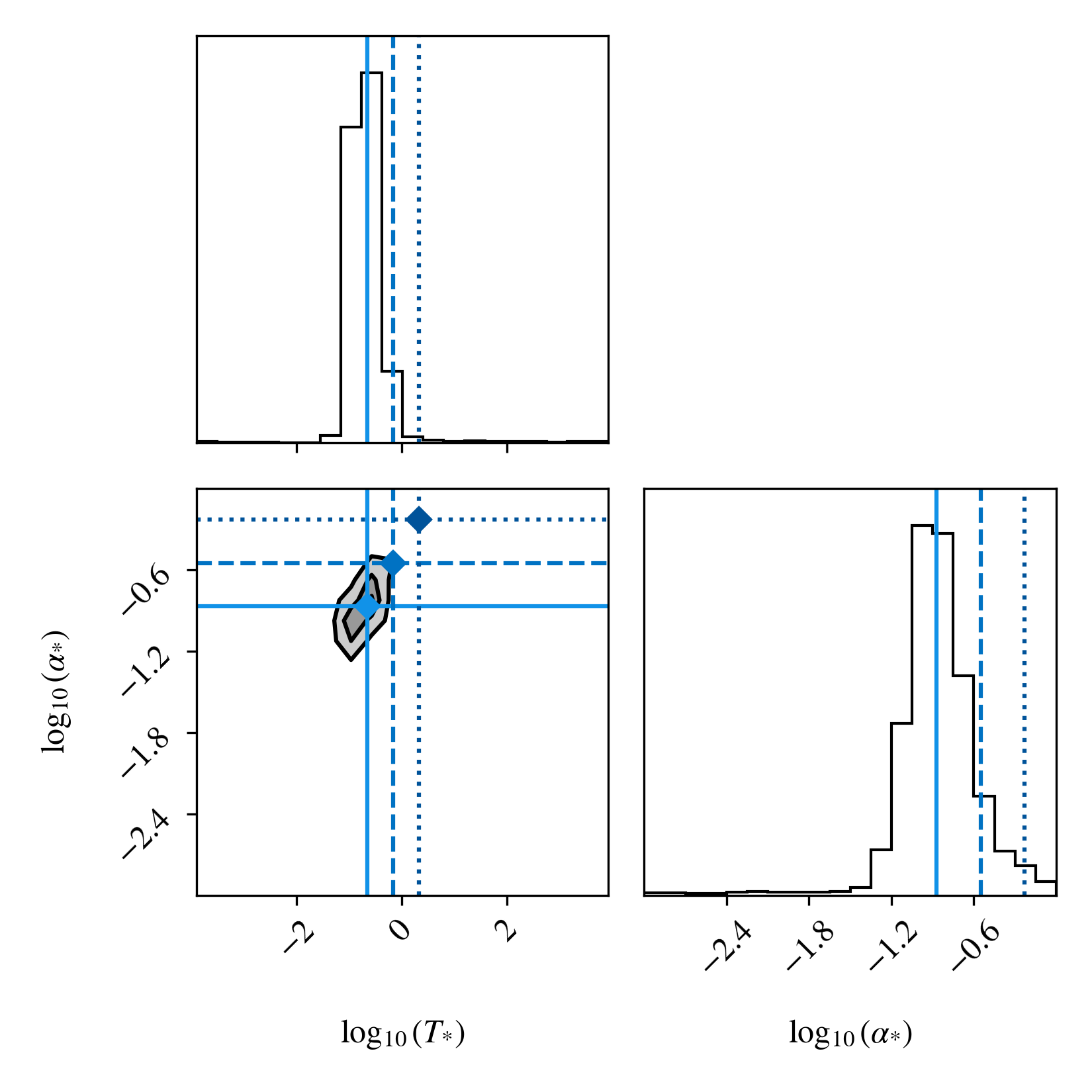}
    \caption{Locations in the prior distribution.}
  \end{subfigure}
  \caption{The injected parameter sets for domain walls.}\label{fig:dw-sm-injected}
\end{figure}

The domain walls case offers us our most interesting outcomes. Now, the signal is highly degenerate in the $T_*$ and $\alpha_*$ parameters; analysis of Eq.~(\ref{eqn:Omega-DW}) indicates that $\Omega_\text{gw}^\text{DW}\propto\alpha_*^2T_*$ for $f\gg f_p$, which holds for much of the domain-wall parameter-space. The peak of the bump-shaped GWB lies well below the LISA band, and so all we can see is the power-law falloff at high frequencies. Thus changes in $T_*$ (which shift the peak right and left) and changes in $\alpha_*$ (which shift the peak up and down) are both seen in the LISA band as a raising or lowering of the power-law amplitude. This can be seen in Fig.~\ref{fig:dw-sm-injected}.
We can also clearly see the S1 point lies on the edge of the $2\sigma$ contour of the prior distribution, while the S2 point is well off of it.

\begin{figure}[h]
  \centering
  \begin{subfigure}[b]{0.5\textwidth}
    \centering
    \includegraphics[width=\textwidth]{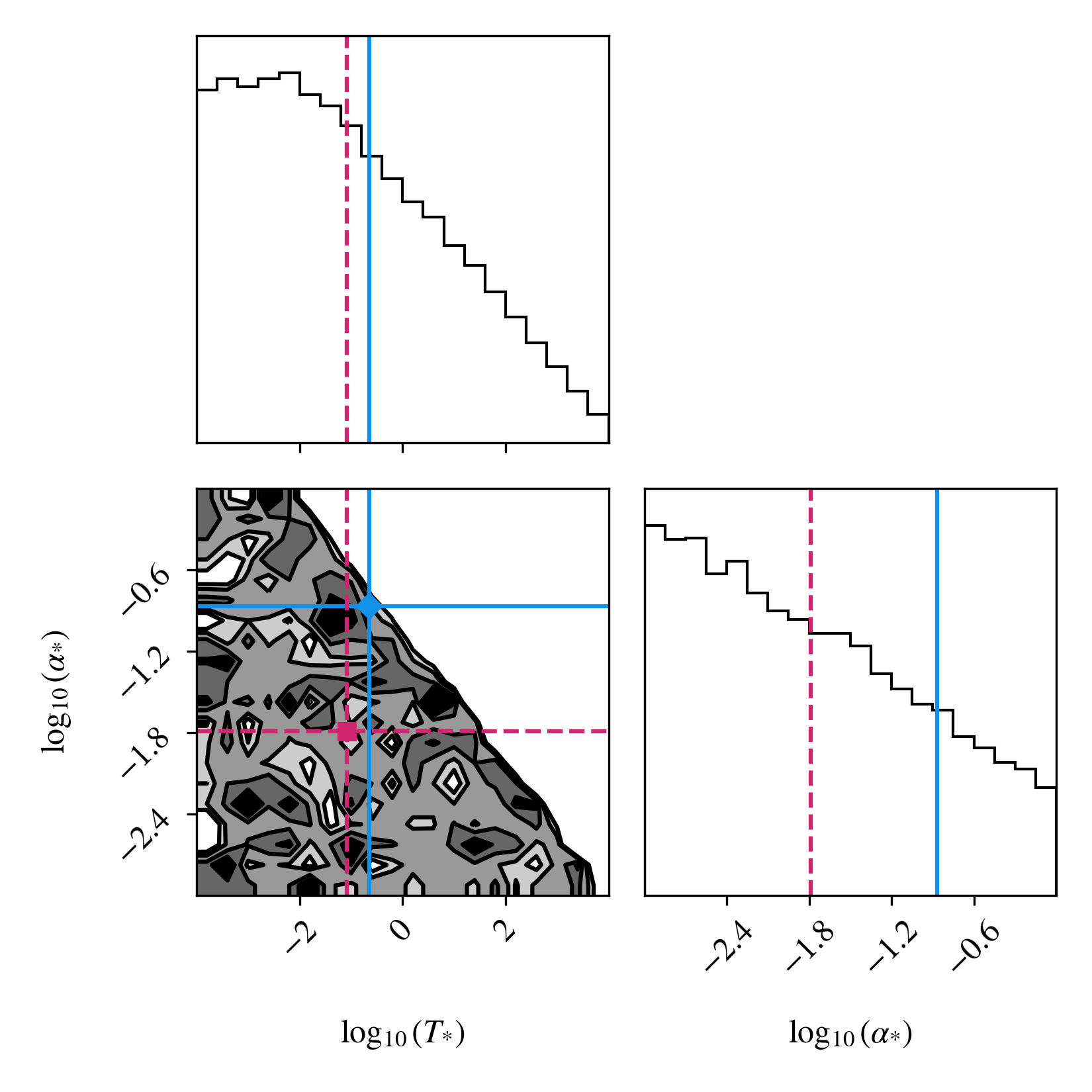}
    \caption{Na\"ive priors.}\label{fig:corner-dw-sm-BE-naive}
  \end{subfigure}%
  \begin{subfigure}[b]{0.5\textwidth}
    \includegraphics[width=\textwidth]{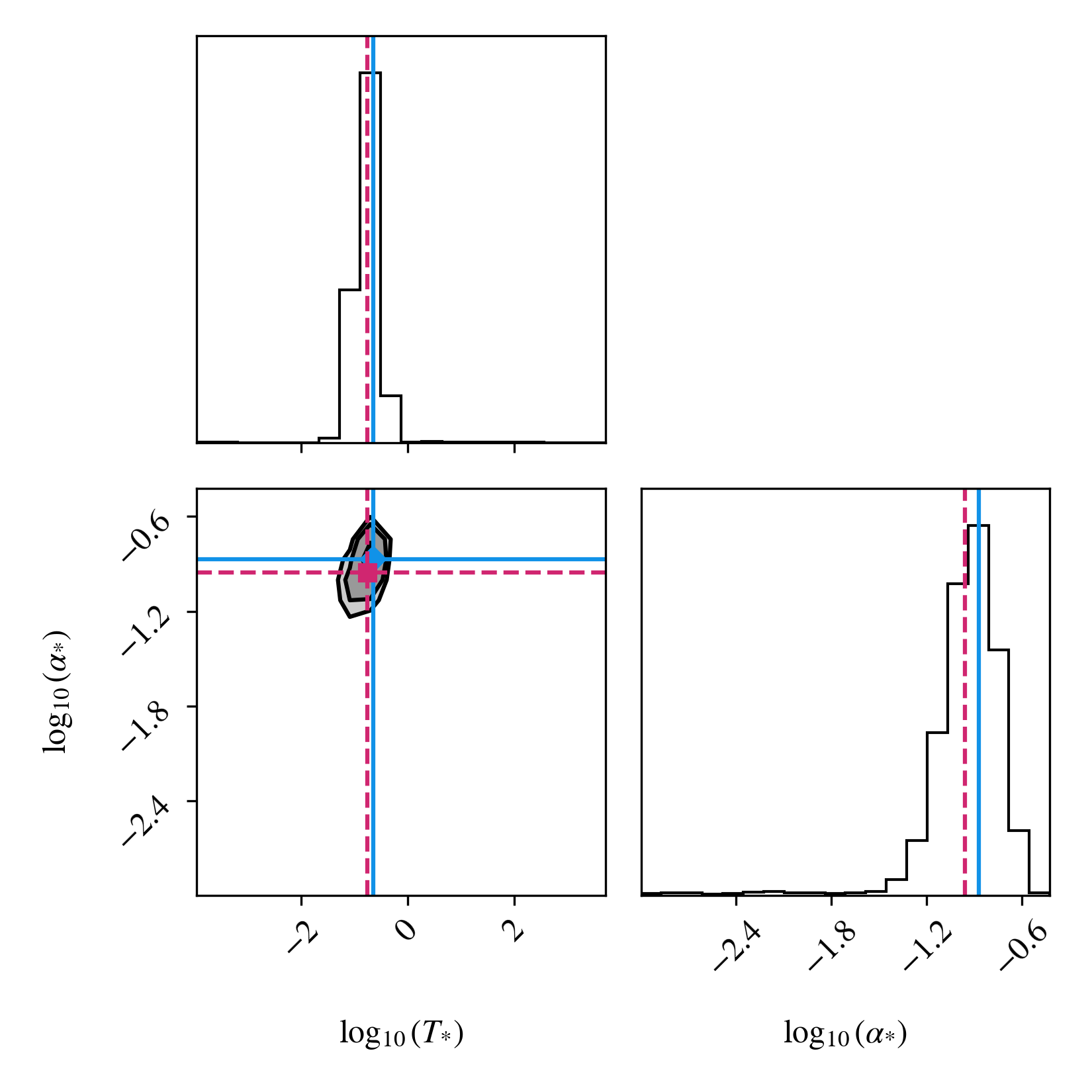}
  \caption{Informed priors.}
  \end{subfigure}
  \caption{Parameter estimation for the domain wall model, BE parameter-set.}\label{fig:corner-dw-sm-BE}
\end{figure}

Now, the importance of information is immediately obvious in Fig.~\ref{fig:corner-dw-sm-BE}, which shows the recovery of the BE parameter-value set for na\"ive and informed priors.
The BE signal is marginal in LISA, barely touching the 4-yr PLIS curve; this is reflected in the recovered distributions, where the diagonal cut in the $T_*$--$\alpha_*$ plane acts to exclude parameter combinations which \emph{would} produce an audible signal in LISA. Effectively no information about the injected parameters can be recovered. On the other hand, the PTA-informed case recovers the injected parameters very well, at about the 13\% credible level. Prior knowledge about the signal allows us to break degeneracies and recover a GWB's parameters where they are otherwise unspecified.

However, this would represent a very lucky case where the domain wall signal is at exactly the BE parameter-set values. A better test will come when we look at injected parameter values nearby, but not exactly, the BE values.

\begin{figure}[h]
  \centering
  \begin{subfigure}[b]{0.5\textwidth}
    \centering
    \includegraphics[width=\textwidth]{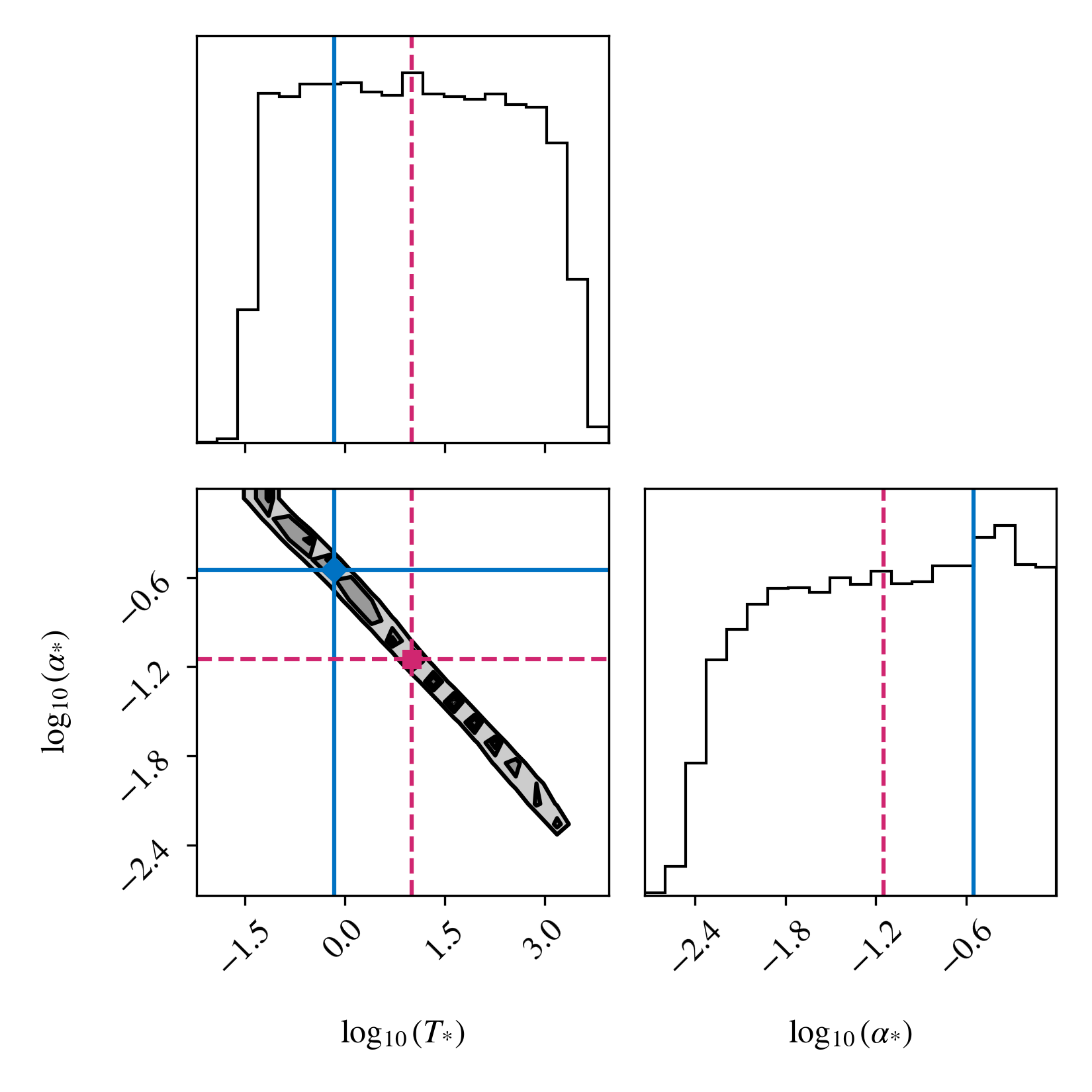}
    \caption{Na\"ive priors.}
  \end{subfigure}%
  \begin{subfigure}[b]{0.5\textwidth}
    \includegraphics[width=\textwidth]{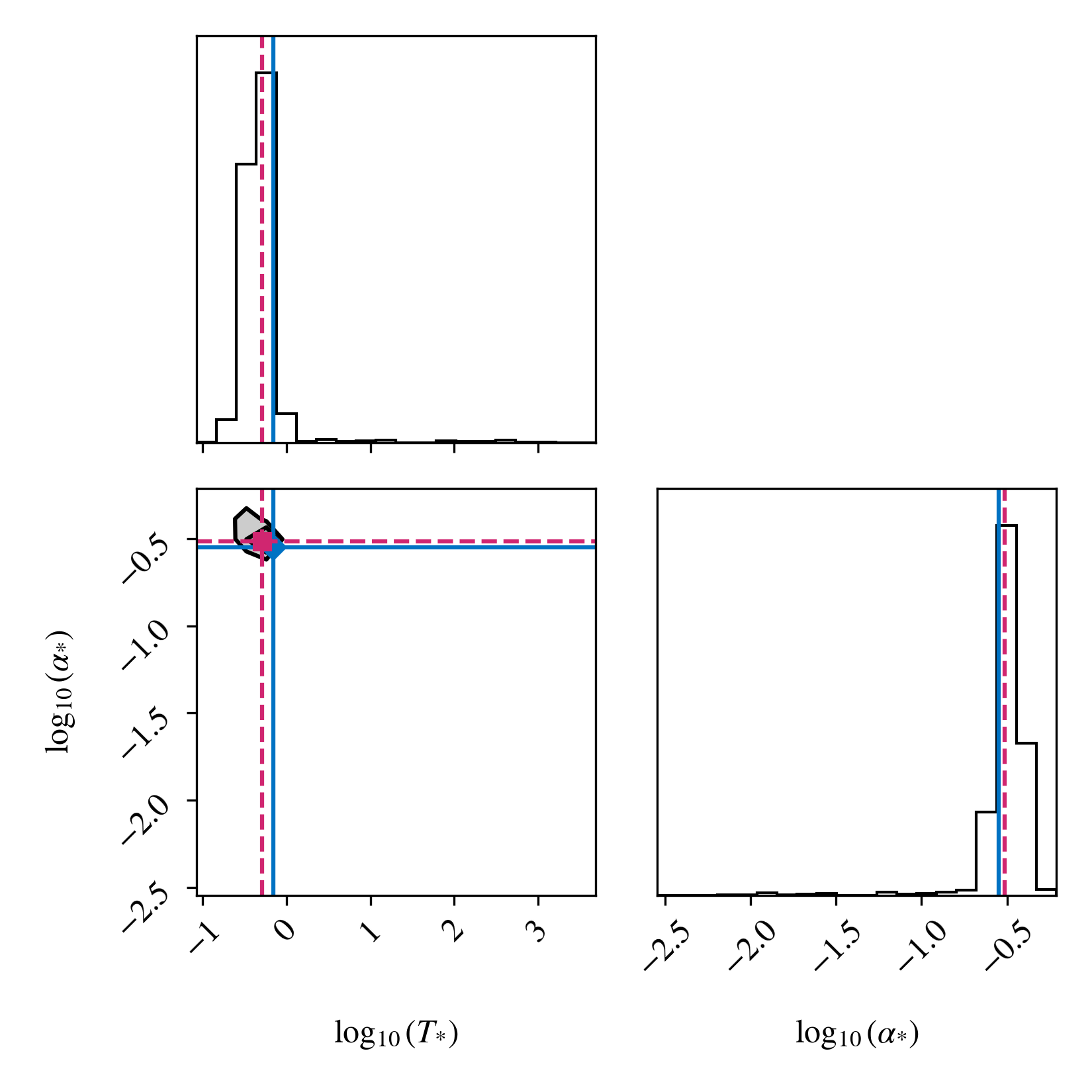}
  \caption{Informed priors.}\label{fig:corner-dw-sm-S1-noiseless}
  \end{subfigure}
  \caption{Parameter estimation for the domain wall model, S1 parameter-set.}\label{fig:corner-dw-sm-S1}
\end{figure}

In such a situation, the use of informed priors still allows for recovery. Consider the S1 case, shown in Fig.~\ref{fig:corner-dw-sm-S1}.
Now, the signal is above the LISA 4-yr PLIS, and so the na\"ive-priors reconstruction illustrates the degeneracy between $T_*$ and $\alpha_*$ (note this degenerate line lies parallel to the diagonal-cut boundary for the BE na\"ive-priors case). However, informed-priors reconstruction still obtains a result consistent with the injected values at about a 51\% credible level.

The recovered value of $T_*$ has been pulled low, towards the prior mode. The opposite effect is seen in $\alpha_*$, where the recovered values tend \emph{away} from most of the prior probability mass, consistent with the degeneracy between these parameters. This low-$T_*$, high-$\alpha_*$ shift is consistent behavior seen on repeated runs at the S1 injected values. It can be understood by noting that the LISA data effectively constrain a line in the $\log_{10}(T_*)$--$\log_{10}(\alpha_*)$ parameter-space, along which the $\log_{10}(T_*)$ prior is narrower than the $\log_{10}(\alpha_*)$ prior. Since these two parameters must shift in opposite directions to maintain $\Omega_\text{gw}$ at the preferred amplitude, the preference is to shift closer to the narrower distribution.

It is also worth noting that the na\"ive priors are providing some roundabout information in the truncation of the diagonal at large $T_*$: this is where increasing $T_*$ any further would move the peak into the LISA band, causing the power-law behavior to develop a curve at lower frequencies which is distinct from the injected data.

\begin{figure}[h]
  \centering
  \begin{subfigure}[b]{0.5\textwidth}
    \centering
    \includegraphics[width=\textwidth]{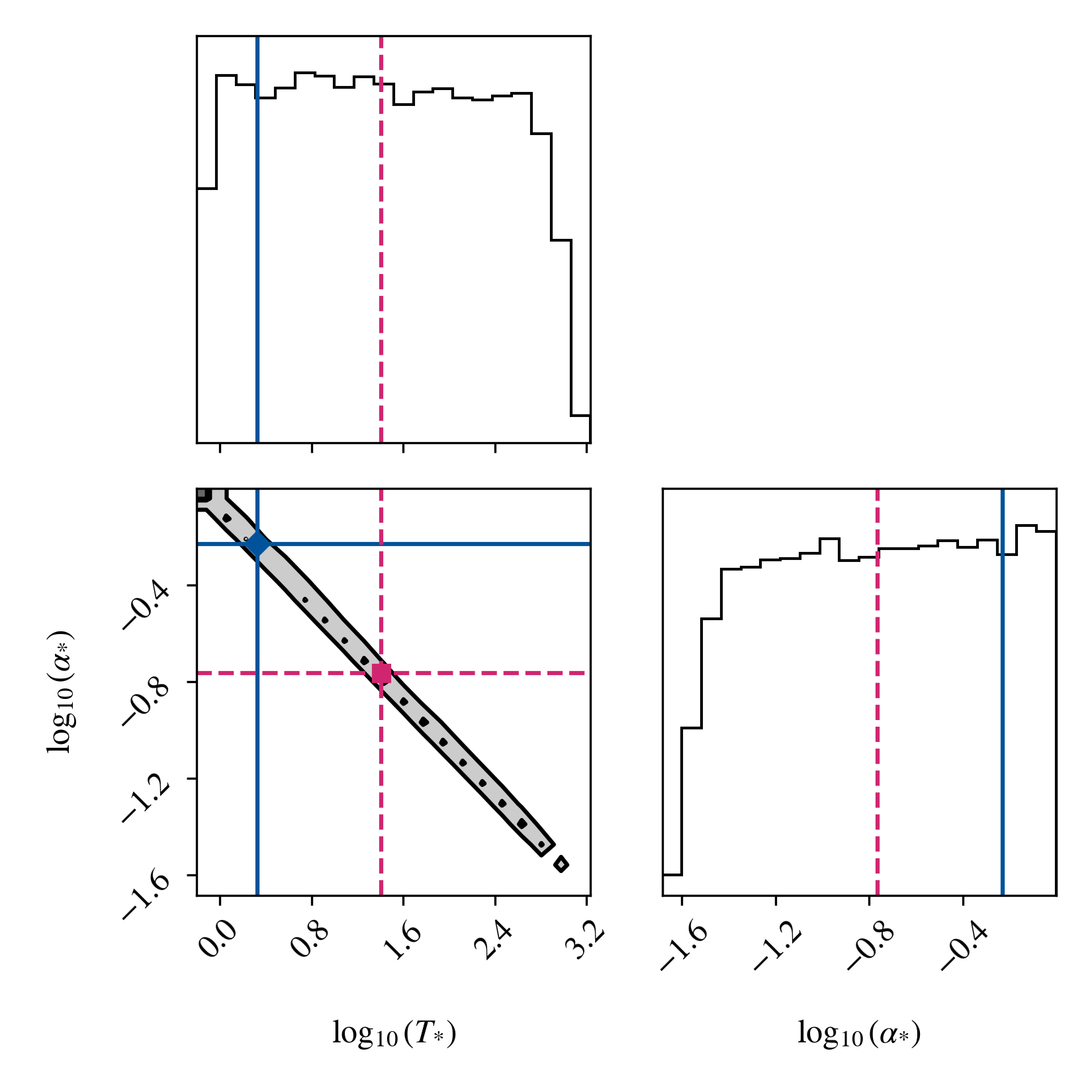}
    \caption{Na\"ive priors.}
  \end{subfigure}%
  \begin{subfigure}[b]{0.5\textwidth}
    \includegraphics[width=\textwidth]{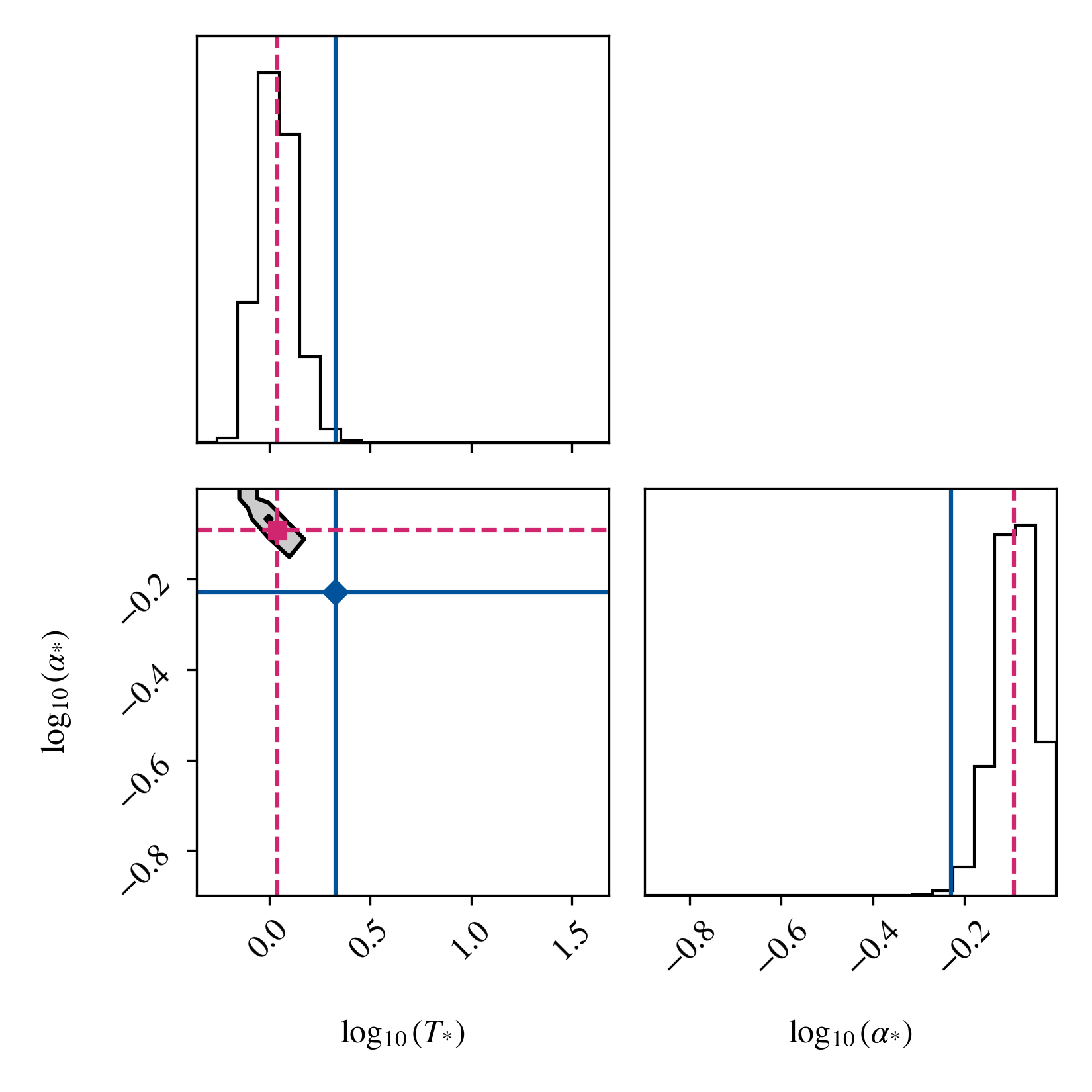}
  \caption{Informed priors.}
  \end{subfigure}
  \caption{Parameter estimation for the domain wall model, S2 parameter-set.}\label{fig:corner-dw-sm-S2}
\end{figure}

Finally, the S2 case is shown in Fig.~\ref{fig:corner-dw-sm-S2}.
For the na\"ive priors, we see the same familiar degeneracy. For the informed priors, we see that the most-likely posterior region has moved farther from the true values. However, here the default contours might slightly mislead: the credible level is still at around 71.3\%. And, the bias is consistent in magnitude across all three parameter-set injections. So even fairly far from the ``most-likely'' prior values, informed priors can still provide a moderately reliable reconstruction of the input parameters.

As with the S1 parameter-set, repeated runs for the S2 parameter-set show that the preference for lower $T_*$ and higher $\alpha_*$ holds; this follows in that in order to fit the GWB well, if $T_*$ moves below the injected value, $\alpha_*$ must move above.

\subsection{Subdominant signals: first-order phase transitions}

Encouraged by the results in domain walls, we now turn to ask: can informed priors help us unearth a signal completely buried by noise? Following a weaker form of Hinchliffe's rule,\footnote{\url{https://en.wikipedia.org/wiki/Betteridge\%27s_law_of_headlines\#Hinchliffe\%27s_rule}}
the answer is ``no''. However, what we do find is still worth discussing as a caveat for general uses of this technique.

\begin{figure}[h]
  \centering
  \begin{subfigure}[b]{0.45\textwidth}
    \centering
    \includegraphics[width=\textwidth]{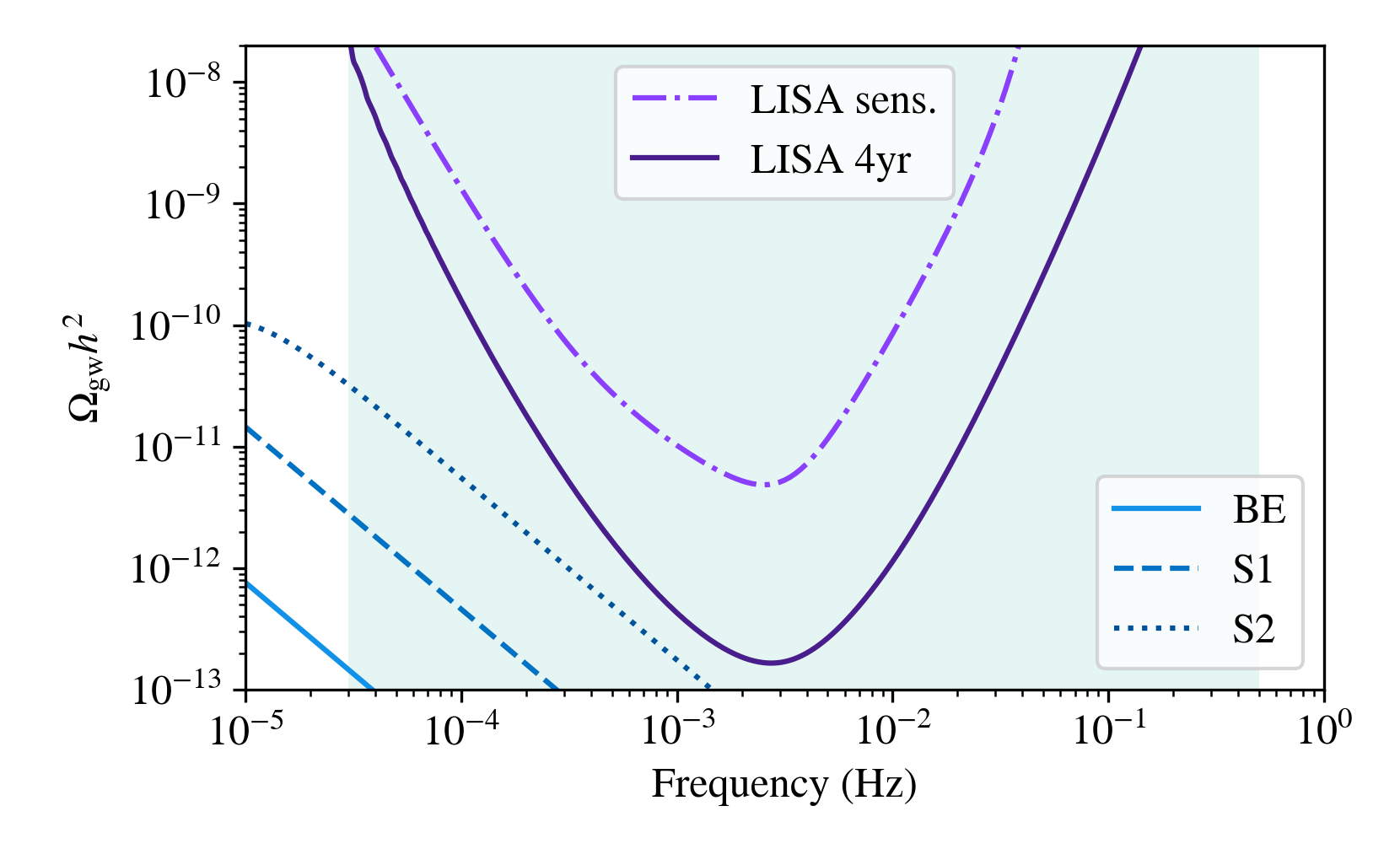}
    \caption{Compared to the LISA sensitivity and 4-yr PLIS curves.}
  \end{subfigure}%
  \hfill
  \begin{subfigure}[b]{0.55\textwidth}
    \includegraphics[width=\textwidth]{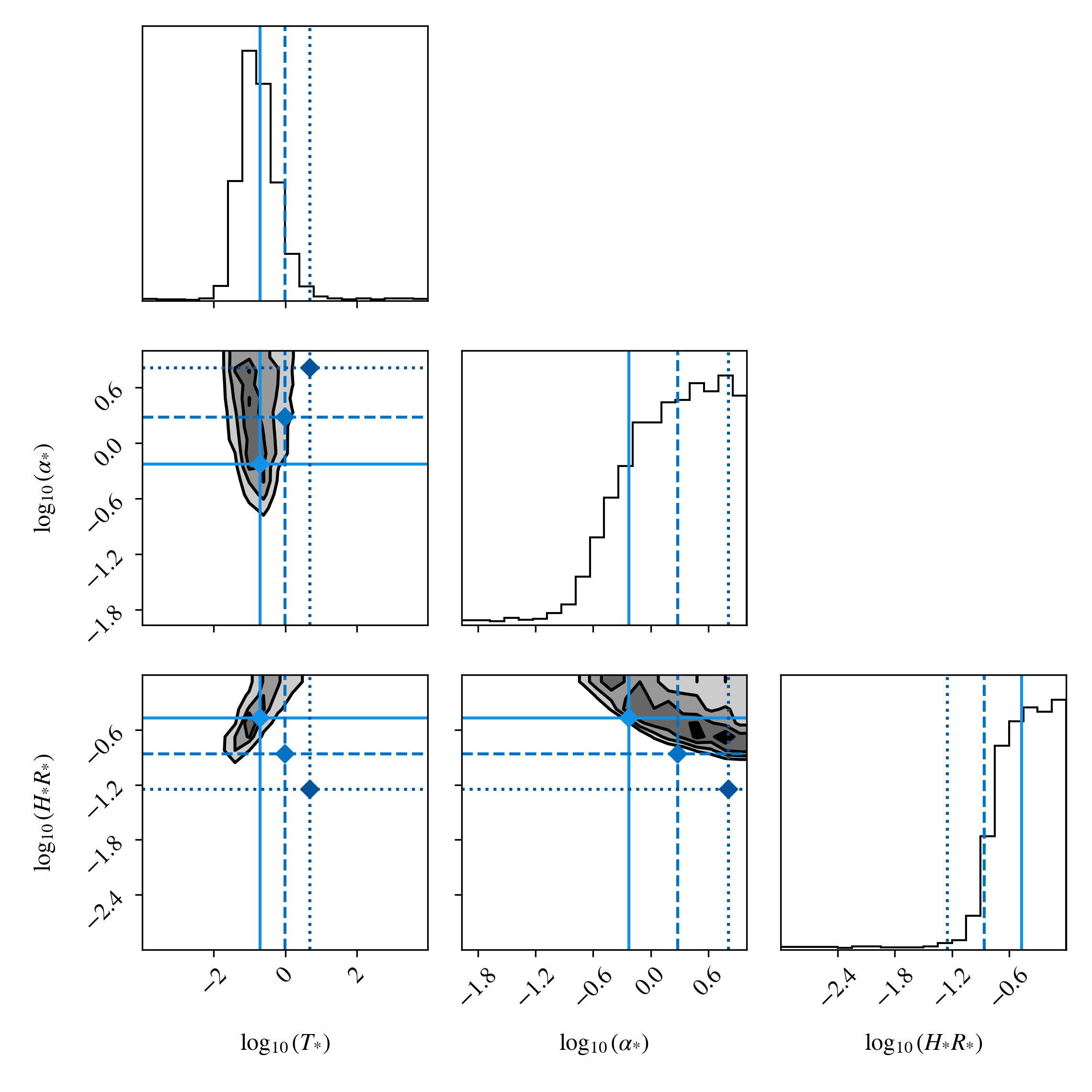}
    \caption{Locations in the prior distribution.}
  \end{subfigure}
  \caption{The injected parameter sets for phase transitions.}\label{fig:pt-bubble-injected}
\end{figure}

First-order phase transitions are modeled with a bump-like GWB, as with domain walls, but with a steeper drop-off at high frequencies. Thus they have the same degeneracy problem as domain walls, with the added complication that FOPT signals which were likely in NANOGrav have SNRs less than 1 in the LISA band. This can be seen in Fig.~\ref{fig:pt-bubble-injected}, which as before shows how GWBs produced by the BE, S1, and S2 parameter value set appear in LISA, and where those sets lie in the prior space.
All of these signals lie below the LISA 4-yr PLIS.

\begin{figure}[h]
  \centering
  \begin{subfigure}[b]{0.5\textwidth}
    \centering
    \includegraphics[width=\textwidth]{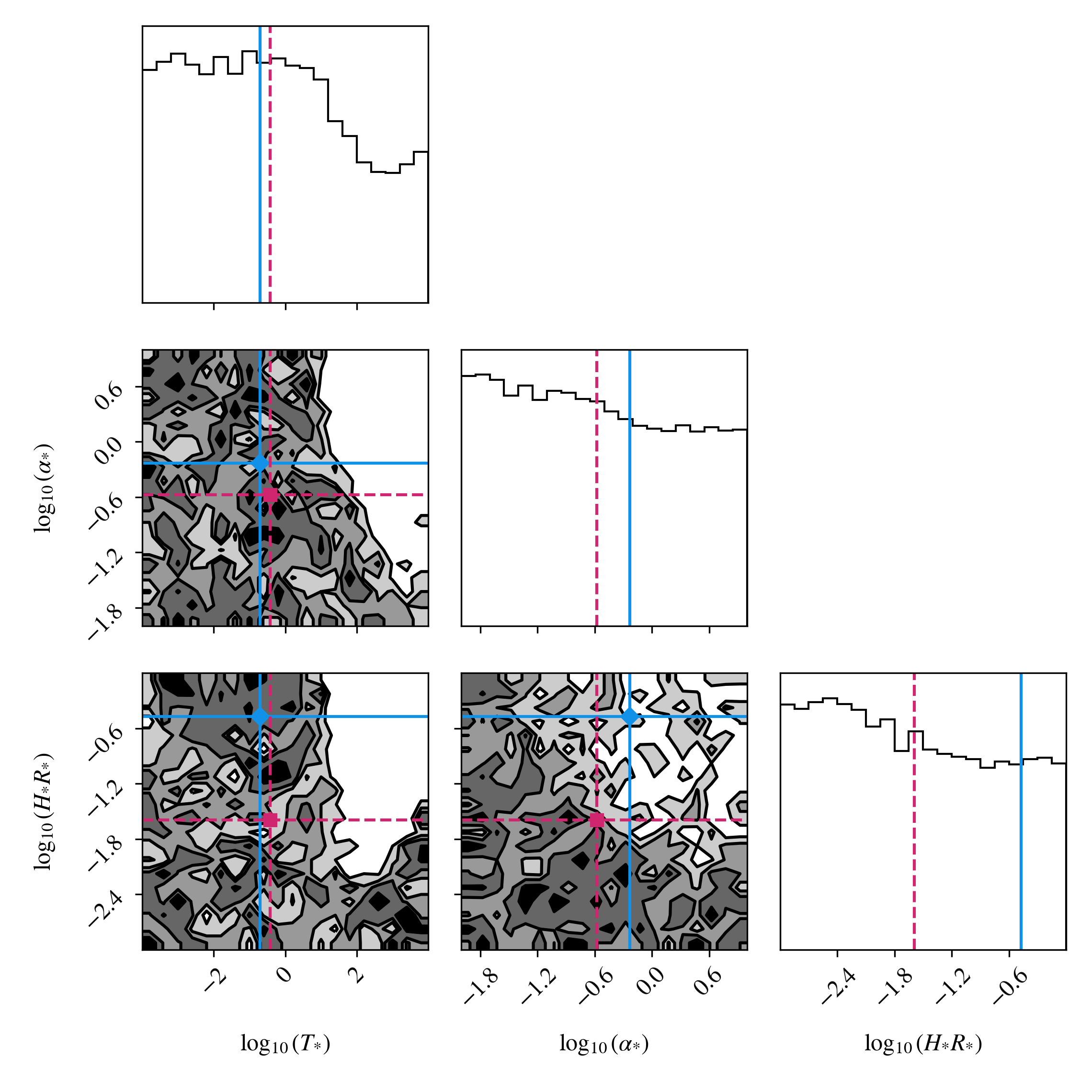}
    \caption{Na\"ive priors.}
  \end{subfigure}%
  \begin{subfigure}[b]{0.5\textwidth}
    \includegraphics[width=\textwidth]{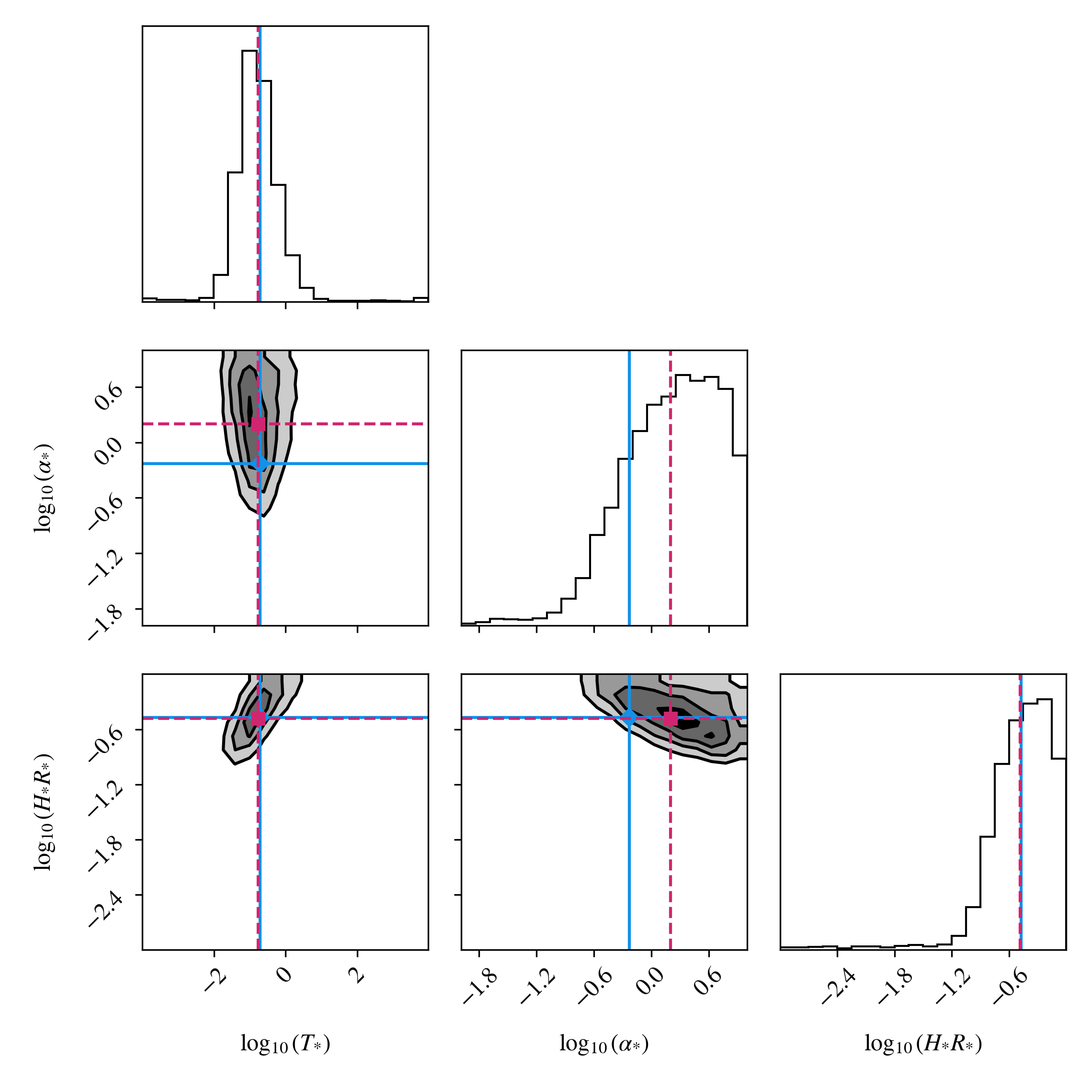}
  \caption{Informed priors.}
  \end{subfigure}
  \caption{Parameter estimation for the first-order phase transition model, BE parameter-set.}\label{fig:corner-pt-bubble-BE}
\end{figure}

Despite the signal being buried deep beneath the noise, the informed priors seem to let us extract the injected values with high accuracy for two of the three parameters, as shown in Fig.~\ref{fig:corner-pt-bubble-BE} for the BE case.
However, inspecting the prior vs. posterior distributions by eye and by numerical metrics (App.~\ref{app:prior-posterior}), we see that this apparent good performance is misleading: all we've done is recover the priors. (The BE and recovered values for $\alpha_*$ disagree because the Bayes estimator mean and the arithmetic mean are different values.) If we look at the credible level, it's perhaps poorer than expected, at 45.7\%. This is largely driven by the poor recovery in $\alpha_*$.

We include this case as an illustration of a potential pitfall of this technique: one must check that the information has actually updated. Otherwise the results may look confident while in fact proving nothing.

The na\"ive priors, meanwhile, indicate by a dip at large temperatures regions of the parameter-space which are excluded from possibility, as they would correspond to when the GWB peak would move into the LISA band and thus definitively produce a signal. This is similar to the diagonal cut seen in Fig.~\ref{fig:corner-dw-sm-BE-naive}. But they are otherwise uninformative, as expected.

We do not show the corner plots for the S1 and S2 cases, as exactly the same result is obtained: the prior is recovered and no new information is gained. This is discussed more in App.~\ref{app:prior-posterior}. Thus the use of informed priors, at least as performed here, cannot unearth a signal from below the noise floor. Our recovery statistics support this idea as well; for S1, the credible level is about 99.7\%, while for S2, the credible level is 100\%\footnote{Owing, of course, to finite numerical precision---in truth $\gamma$ is a number too close to $1$ for us to distinguish.}, or (effectively) infinitely far from the posterior peak. Meanwhile, the biases for $\log_{10}(T_*)$ and $\log_{10}(H_*R_*)$ jump significantly as we go from the BE to S1 and S2 cases.

\begin{figure}[h]
  \centering
  \includegraphics[width=0.5\textwidth]{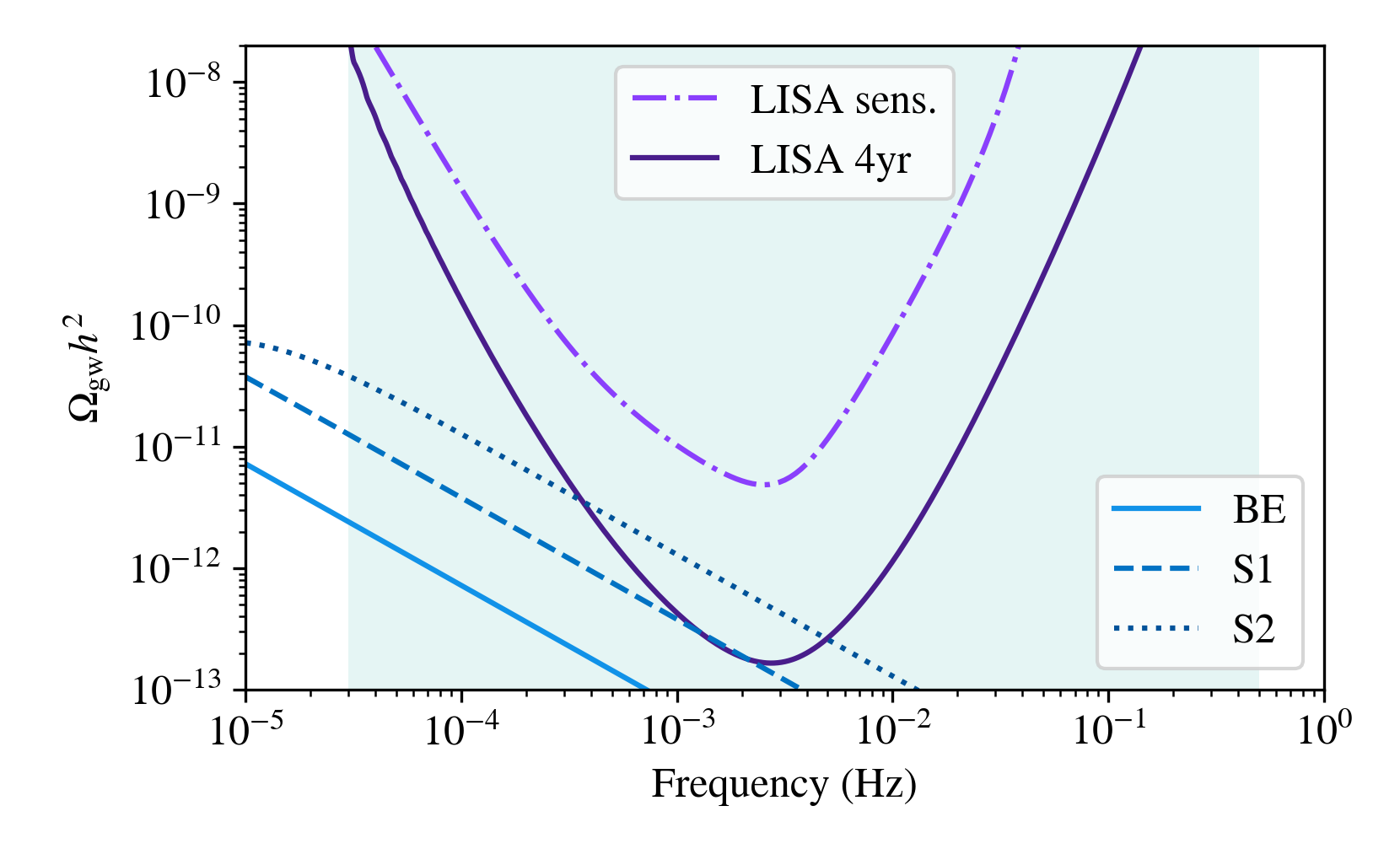}
  \caption{The injected parameter sets for phase transitions with $b=1.0$, compared to the LISA sensitivity and 4-yr PLIS curves.}\label{fig:pt-bubble-x-injected}
\end{figure}

As a result, PTA information for classes of phase transitions with $b\geq 1.5$ would not be helpful in LISA, as greater falling-edge slopes would lead to even greater suppression of the signal at LISA frequencies. However, there is still a model, within our parameter-space and falling at the shallow end of the $b$ considered in the literature, where phase transitions \emph{could} be seen in LISA: those using the ``envelope'' model, where $b=1.0$. As shown in Fig.~\ref{fig:pt-bubble-x-injected}, the S1 parameter-set is marginally detectable, and the S2 should be detectable.
Unfortunately, the S1 case is slightly too marginal for reliable reconstruction, and the S2 case is far enough from the prior mass that the reconstruction quality is poor. Repeated runs at the S2 injected value produce $\gamma$ values $\approx 1$, and so the true values cannot be reliably recovered.

\subsection{Visibility in the LISA band}\label{ssec:visibility}

\begin{figure}[h]
  \centering
  \includegraphics[width=0.5\textwidth]{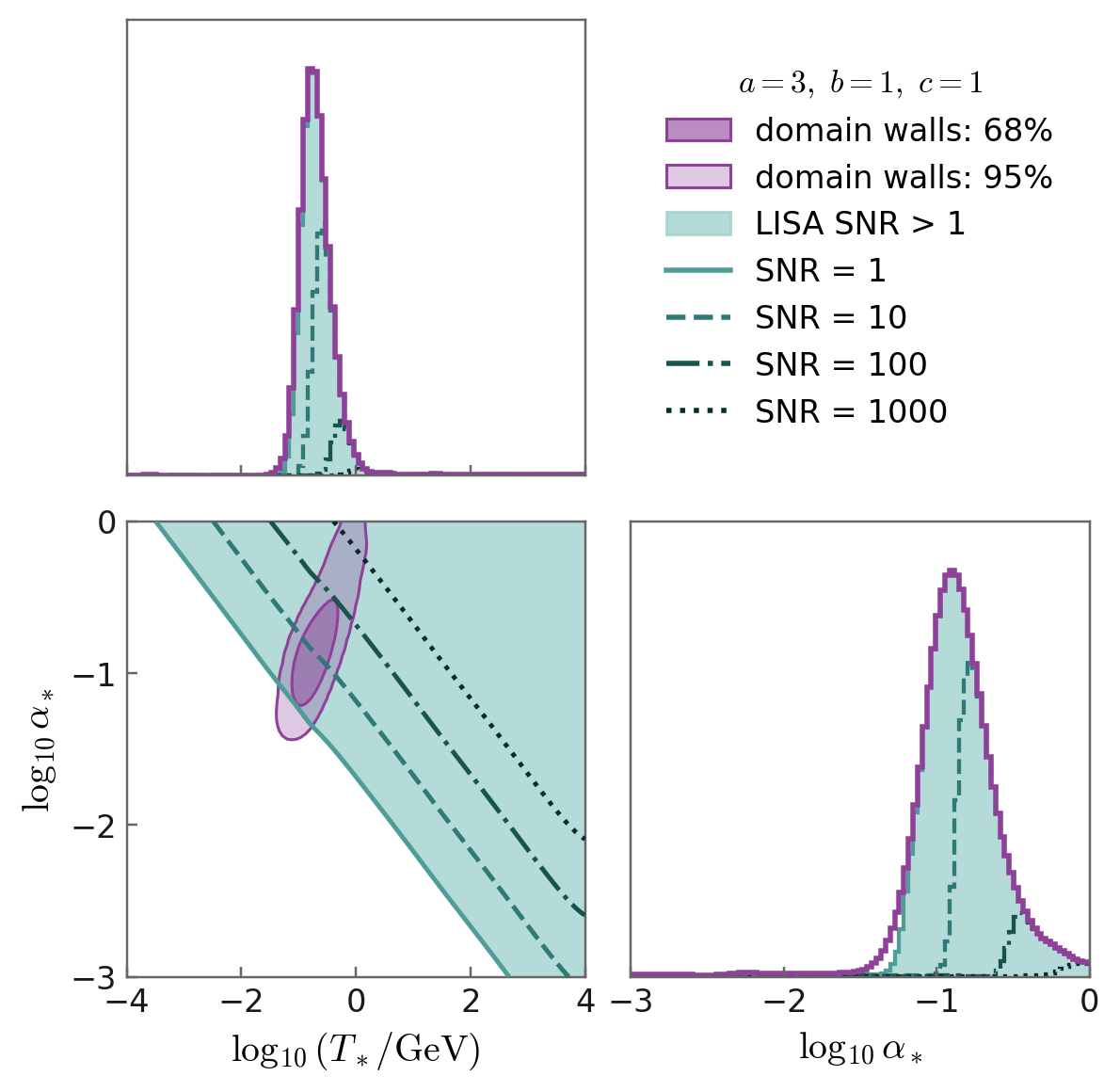}
  \caption{The prior distribution for the domain wall physical parameters compared to parameter choices which lead to varying SNR levels in LISA. About 95\% of the prior mass has SNR$>1$ in LISA}\label{fig:dw-sm-snr}
\end{figure}

As seen in the preceding sections, an important criterion for this technique to work is that the signal is loud enough in the LISA band. We are therefore interested to know: how much of each model's prior volume leads to a signal which meets this criterion? As a rough check, we scan each model's parameter-space and calculate the SNR against the LISA 4-yr PLIS. Then we can compare the prior distribution to the SNR contours to get a sense of where these models are detectable. A visualization of such results for domain walls is shown in Fig.~\ref{fig:dw-sm-snr}.
A numerical summary of the SNR results is given in Table~\ref{tbl:snrs}.
\begin{table}
  \centering
  \begin{tabular}{l|llll}
  \textbf{Model} & \textbf{SNR$>1$} & \textbf{SNR$>10$} & \textbf{SNR$>100$} & \textbf{SNR$>1000$}\\\hline
  Cosmic strings & 100\% & 100\% & 100\% & 88\%\\\hline
  Domain walls & 95\% & 49\% & 10\% & 1.7\%\\\hline
  Phase transitions & 9.1\% & 1.8\% & 0.6\% & 0.3\%
  \end{tabular}
  \caption{The percentage of each model's informed-prior distribution which leads to an SNR in LISA at or above various thresholds.}\label{tbl:snrs}
\end{table}
These results are weighted according to the informed prior distribution, and so one reading of the entries is as ``for a random draw of parameters, this is the percentage of results which will lead to an SNR of this value or greater''. Note also that these results are found using $b,c=1,1$ and $a,b,c=2,1.5,2$ for the domain wall and phase transition models, respectively (i.e., the values predominantly used in the preceding sections).

Perhaps not surprisingly, cosmic strings are loud throughout the parameter space. Domain walls are quite detectable, with about half of the parameter-space producing signals with SNR of ten or greater. The marginal nature of phase transitions is easy to see by this metric as well; most of the informed prior distribution is subdominant in LISA, with SNR$<1$.

Although we have presented this result last, in practice, it's best used as an early check for the region of parameter space which would be most useful or productive to explore for forecasts in future detectors.

\section{Discussion}\label{sec:discussion}

Using informed priors over na\"ive priors for new-physics searches allows us to break degeneracies in the mapping from parameter-space to a GWB seen at higher frequencies, as in the case of a falling power-law tail. Recovery remains fairly faithful for parameter sets near to the most-likely values, provided the signal is above the instrumental noise floor. As we move farther away from the most-likely region of parameter-space, recovery quality degrades although it remains fairly robust if the motion is in the direction of louder signals.

If no degeneracy exists in the mapping, informed priors are not particularly better than na\"ive priors. We would interpret this to mean that one may as well use the informed priors; \emph{not} using them, and reverting to na\"ive priors, is discarding information. What can be gained here is insight into how much additional information about the parameter distribution can be learned from future gravitational-wave detectors. Of course, this does depend on the search in question being reasonably close to the part of parameter-space where the informed priors differ from the na\"ive priors; for our cosmic string case, for example, $\log_{10}(G\mu)\lesssim -12.0$ is flat for either prior choice.

Even if degeneracy exists in the mapping, one should be careful that the signal is also above the instrumental noise floor. Here the danger is that the posteriors will simply recover the priors, and so the result will be erroneously confident in the outcome. Our diagnostics of this case have relied somewhat on knowing the true value of the parameters, as in the $\gamma$ and $\hat b$ statistics; practically speaking, something like the null-injection comparison done in App.~\ref{app:prior-posterior} could be used even in the case of an unknown true value to indicate that the result may not be as informative as we wish.

We then turn to considering how this approach will work in the future. We looked at data products derived from the NANOGrav 15-yr data release~\cite{the_nanograv_collaboration_2023_7967585} here, but data products derived from a future release would work just as well. We simply need the posterior distributions resulting from best-fit analyses of new-physics-sourced GWB to the dataset. For NANOGrav data, this can easily be done with the \texttt{PTArcade} software package~\cite{PTArcade}, which is the tool used within NANOGrav to produce the chains we used in this work. \texttt{PTArcade} is also flexible enough that any new physics signal can be tested, so long as its GWB can be written down analytically or in data tables. 

Put another way, one is not limited to just the fifteen new-physics models looked at in the 15-year data release. Nor is one limited to just NANOGrav data; so long as the data are open and the appropriate tool exists for conducting a new-physics search, a data-informed prediction is possible. Similarly, one is not limited to just LISA; if the sensitivity curve information is available, the detector can be used here. Our choice of LISA was one of proximity: of planned GW detectors, it's the one that's most likely to be next brought online; and, we were already familiar with its sensitivity curve and some new-physics searches therein. Even more relevant for forecasting PTA-informed signals would be measurements of microhertz-regime GWs~\cite{Blas:2021mqw,Blas:2026xol,Boddy:2026ykn}, whose adjacency to the nanohertz band means that many more new physics signals could reasonably appear in both. In particular, the phase transitions which are too quiet to be seen in LISA should be measurable in the microhertz assuming reasonable detector sensitivities, and informed priors can break parameter degeneracies.

This approach has largely been positioned as a forecasting technique: given what information we have \emph{today}, what can we say about future detectability? Consider now that we're in the year 204X. LISA has flown and collected data in the millihertz band. A multi-detector joint analysis for a GWB seems to be a more natural choice compared to the sequential approach we outline here. We don't dispute this point; the only potential counterpoint is that a joint analysis requires co\"ordination amongst the collaborations, and should in theory produce the same results as a sequential search.

\subsection*{Acknowledgements}

We are grateful to members of the NANOGrav New Physics Working Group for feedback at various stages of this project. This work was supported by U.S. National Science Foundation grant no. 2532438, ``Exploring New Physics with More Accurate Signals from Cosmic Strings''.

\subsection*{Data availability}

The code used in this project is hosted on GitHub; the repository is currently private and access is available by request.
The repository includes GWB templates, the parameter-estimation routine and utility code, dictionary templates, and the prior-constructor code as well as the prior grids. It does not include code used to make plots or calculate statistics, nor does it include raw data provided elsewhere.

\bibliography{references}

\appendix

\section{Prior--posterior comparisons}\label{app:prior-posterior}

In this Appendix, we compare the prior and posterior distributions for our parameter estimation routines in three ways: visually; with the Kullback--Leibler (KL) divergence,
\begin{equation}
  D_\text{KL}(P'|P) = \int_\mathcal{X}p'(\vec\theta)\ln\left(\frac{p'(\vec\theta)}{p(\vec\theta)}\right)\,d\vec\theta\,,
\end{equation}
where $P'$ is the posterior distribution, $P$ is the prior distribution, $\vec\theta$ is the parameter vector, and $\mathcal{X}$ indicates the parameter space; and with the geometric-mean ratio of prior width to posterior width in the physical parameters,
\begin{equation}
  R = \left(\sqrt{\frac{|\Sigma(P)|}{|\Sigma(P')|}}\right)^{1/N_p}\,,
\end{equation}
where $\Sigma$ indicates the covariance matrix and $N_p$ is the number of parameters. In all cases, we'll be concerned with the posteriors recovered using our PTA+BHB informed prior.

We use a $k$-nearest-neighbor implementation for calculating the KL divergence; testing against draws from identical distributions, which should have $D_\text{KL}=0$, indicates a typical variation of $\approx 1/\sqrt{N_\text{eff}}$, where $N_\text{eff}$ is the effective number of independent samples in the shorter of the two chains compared. For the physical parameters of strings, walls, and phase transitions respectively, this suggests a variation of $\pm 0.0111$, $\pm 0.0167$, and $\pm 0.0131$.

Table~\ref{tbl:pp-stats} gives the results of calculating $D_\text{KL}$ and $R$ for our three new physics models and three injected parameter-sets, averaged over ten realizations each. The quoted standard deviations on $D_\text{KL}$ are consistent with the estimated scatter of our implementation.
\begin{table}[h]
  \centering
  \begin{tabular}{l|cc|cc|cc}
    & \multicolumn{2}{c|}{\textbf{Cosmic strings}}
    & \multicolumn{2}{c|}{\textbf{Domain walls}}
    & \multicolumn{2}{c}{\textbf{Phase transitions}} \\
    \cmidrule(lr){2-7}
    \textbf{Injection}
    & $D_\text{KL}$ & $R$
    & $D_\text{KL}$ & $R$
    & $D_\text{KL}$ & $R$ \\
    \midrule
    \textbf{BE} & $3.72\pm 0.0101$ & $32.3\pm 0.167$ & $0.314\pm 0.0106$ & $1.25\pm 0.0473$ & $0.140\pm 0.00845$ & $1.04\pm 0.0355$ \\
    \textbf{S1} & $3.28\pm 0.0106$ & $20.4\pm 0.211$ & $2.74\pm 0.0434$  & $2.51\pm 0.118$  & $0.137\pm 0.0119$ & $1.05\pm 0.0415$ \\
    \textbf{S2} & $2.82\pm 0.0106$ & $13.0\pm 0.109$ & $6.31\pm 0.0139$  & $4.56\pm 0.0647$ & $0.142\pm 0.0115$ & $1.07\pm 0.0400$ \\
    \bottomrule
  \end{tabular}
  \caption{The Kullback--Leibler divergence $D_\text{KL}$ and prior-to-posterior width ratios $R$ for the three new physics models studied at the three parameter sets given in Table~\ref{tbl:injected-values}. These results are averaged over ten realizations. These results indicate that the cosmic string and domain wall cases update the posterior, while the phase transitions simply recover the prior.}\label{tbl:pp-stats}
\end{table}

For cosmic strings, we just report the numerical results. For all three parameter-sets, the divergence and ratio strongly indicate that the distributions are different, and thus information has been gained in the parameter-estimation process. Both measures decrease as we go BE--S1--S2, consistent with the string GWB's SNR decreasing and thus the spread on the reconstruction growing.

\begin{figure}
  \centering
  \begin{subfigure}[b]{0.33\textwidth}
    \centering
    \includegraphics[width=\textwidth]{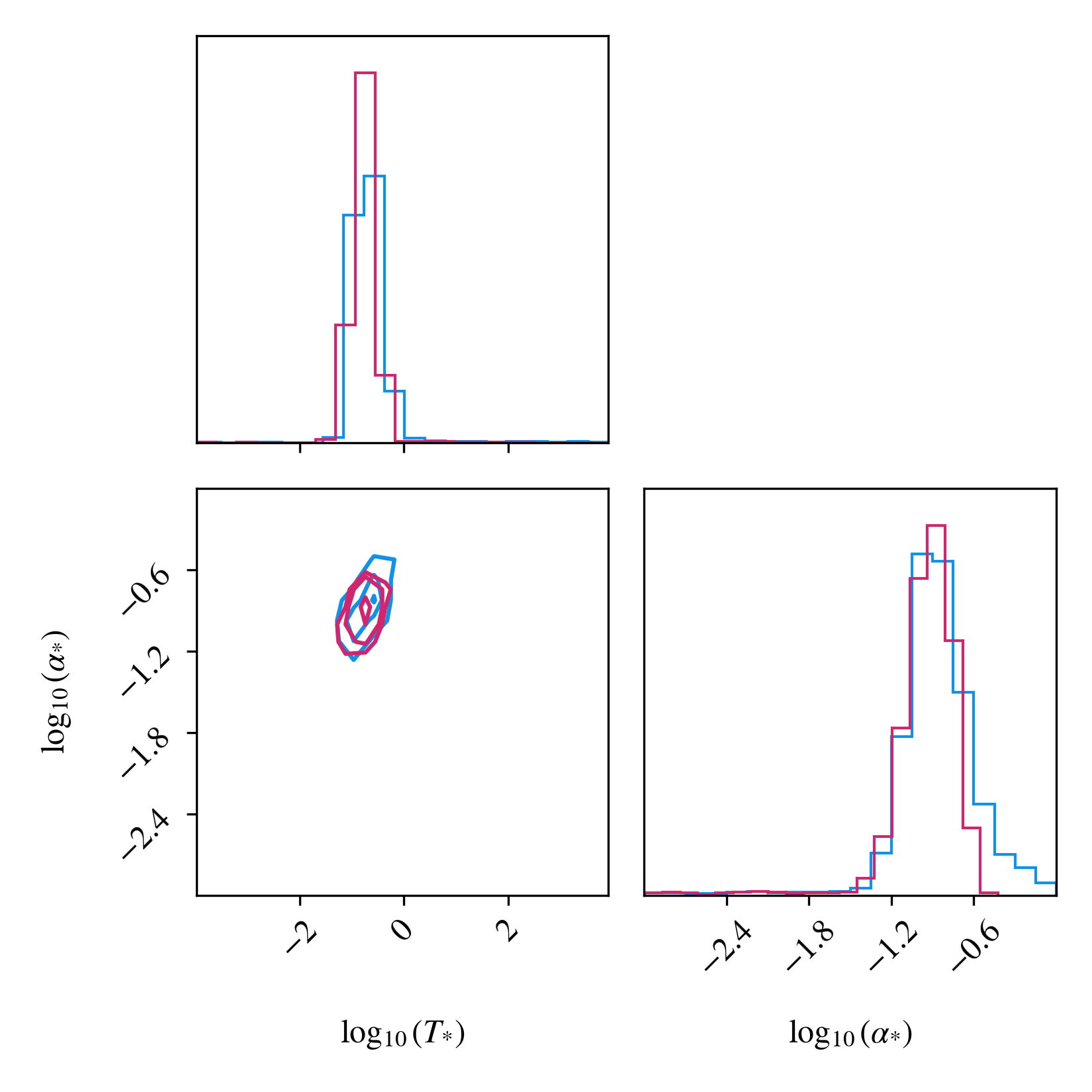}
    \caption{BE parameters}\label{fig:pp-dw-BE}
  \end{subfigure}%
  \begin{subfigure}[b]{0.33\textwidth}
    \includegraphics[width=\textwidth]{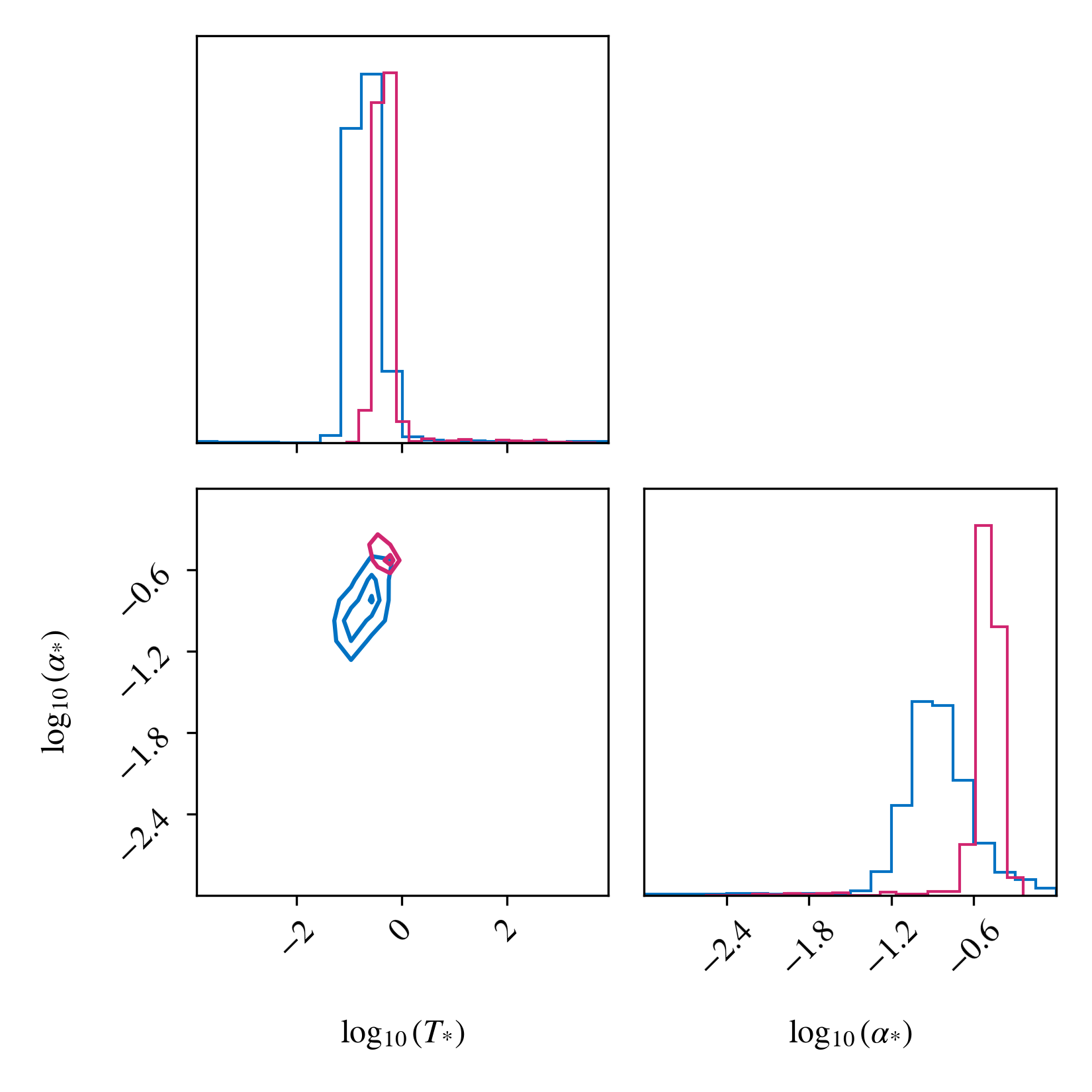}
  \caption{S1 parameters}
  \end{subfigure}%
  \begin{subfigure}[b]{0.33\textwidth}
    \includegraphics[width=\textwidth]{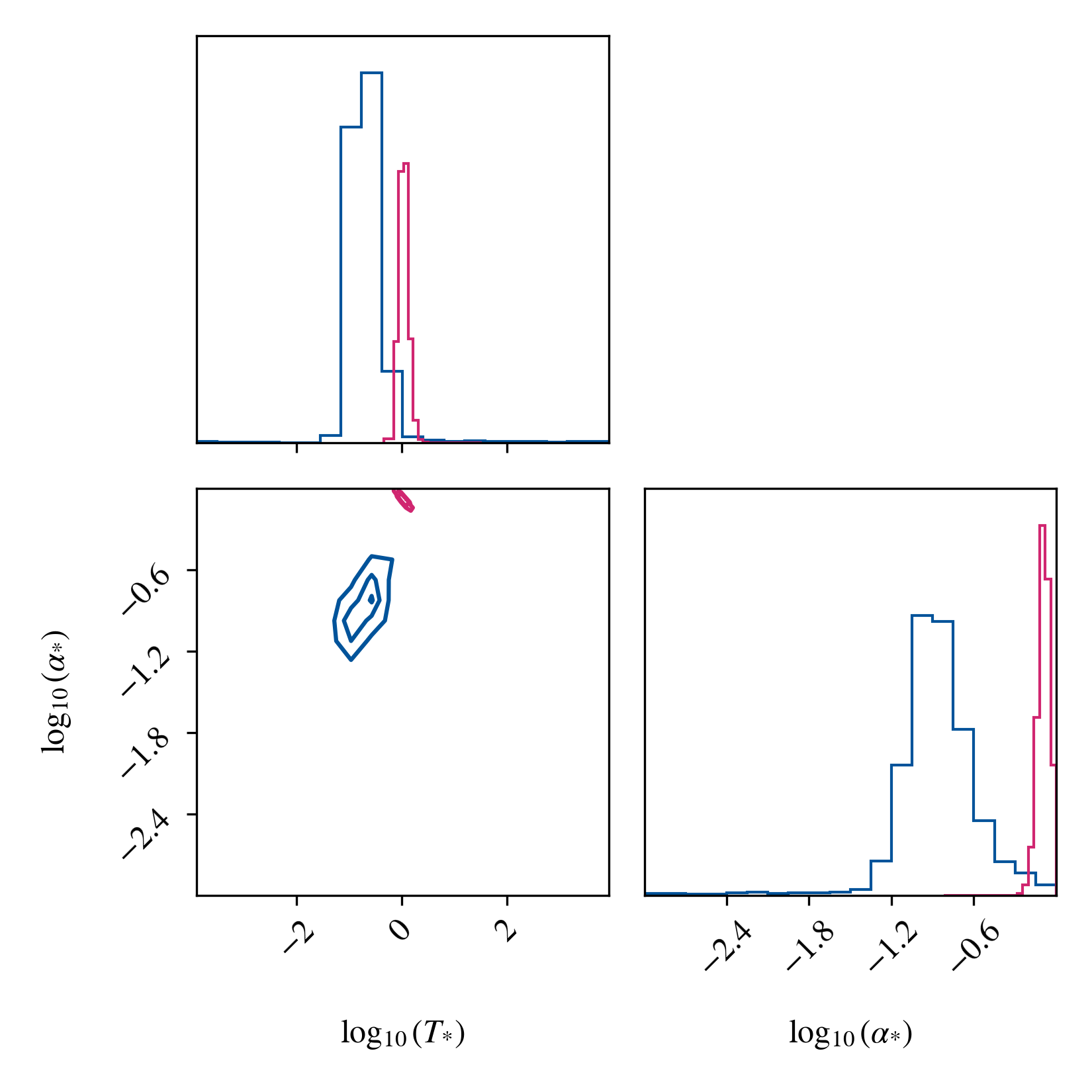}
  \caption{S2 parameters}
  \end{subfigure}
  \caption{Comparisons of the informed prior (blue) and posterior (magenta) distributions for parameter estimation for a domain wall GWB.}\label{fig:pp-dw}
\end{figure}

For domain walls, we show the informed prior and posterior corner plots overlaid in Fig.~\ref{fig:pp-dw}.
The difference is clear for the S1 and S2 cases, as is reflected in the $D_\text{KL}$ and $R$ values of Table~\ref{tbl:pp-stats}. The BE case deserves a bit more attention. Because we injected a signal at the BE parameter values, it's not too surprising that the change is minor. The typical width of the credible regions has shrunk by only about 20\%, and we've gained a mere $0.314$ nats of information. Visual inspection of Fig.~\ref{fig:pp-dw-BE} indicates that most of this shrinkage happens in the direction perpendicular to the $T_*$--$\alpha_*$ degeneracy line---or, the recovery has tightened the bounds around the direction where new information \emph{can} be gained by LISA. Note the shrinkage in the perpendicular direction holds as well in the S1 and S2 cases, where it's much more pronounced. Thus we feel confident in saying that the BE case for domain walls is not simply recovering the prior.

\begin{figure}
  \centering
  \includegraphics[width=0.50\textwidth]{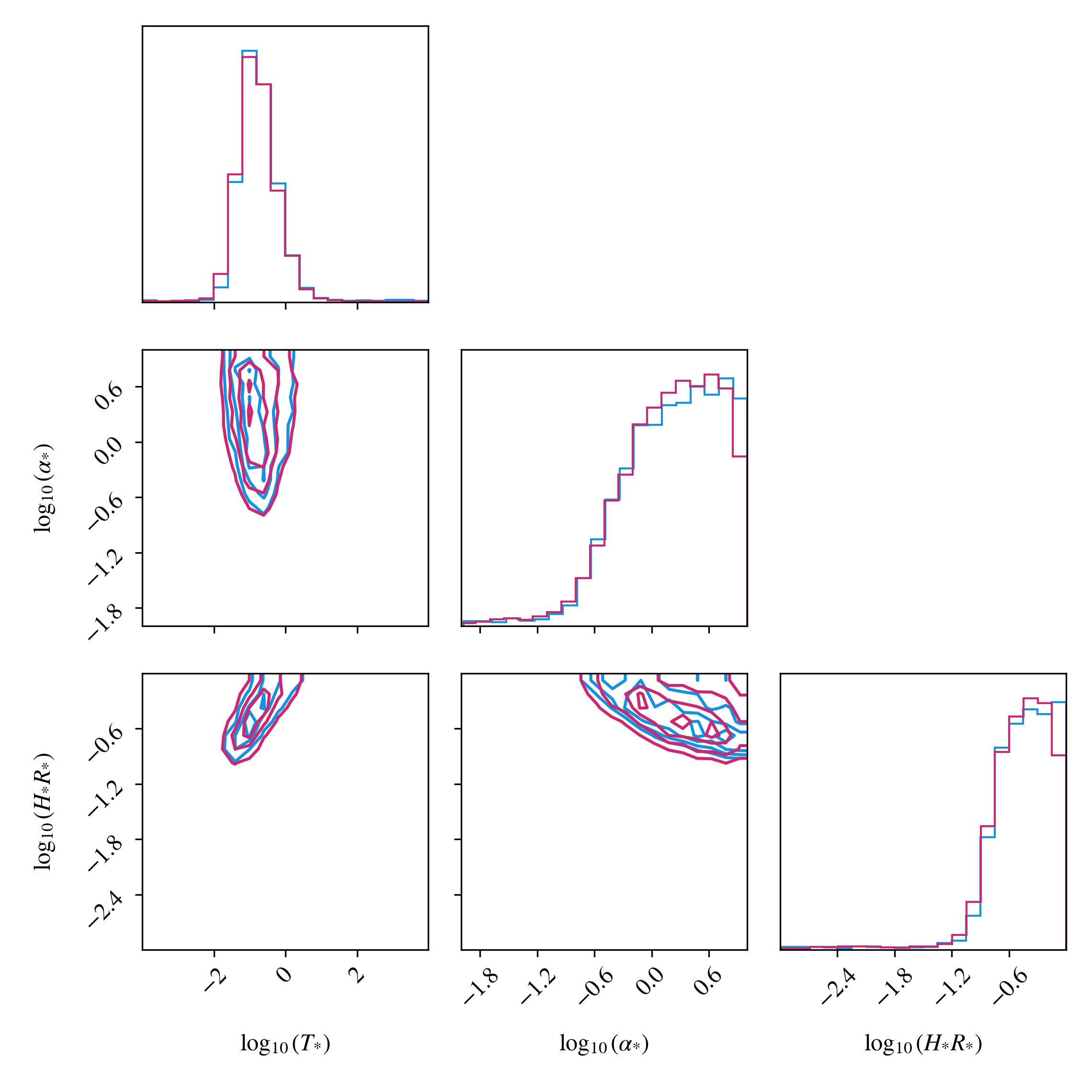}
  \caption{Comparisons of the informed prior (blue) and posterior (magenta) distributions for parameter estimation for a phase transition GWB, injected at the BE parameter values.}\label{fig:pp-pt}
\end{figure}

Finally, we turn to phase transitions. The BE corner plots for the na\"ive and informed cases were given in Fig.~\ref{fig:corner-pt-bubble-BE}; in Fig.~\ref{fig:pp-pt}, we show a comparison of the informed prior and posterior in the case of recovery performed on a signal injected with the BE parameter values.
Making the same plot for the S1 and S2 cases produces nearly identical results: the prior and posterior overlap completely. However, we still have a $D_\text{KL}$ which is statistically nonzero, being many standard deviations away. We claim that this \emph{does} represent information gain from this run: the information gained when LISA sees nothing.

To test this, we performed ten further ``null injections'', starting the walkers near the phase transition BE values and using the phase transition parameters and PTA+BHB informed priors, but with no signal added to the data (i.e., a noise-only run). The averaged KL divergence of these runs was $0.131\pm 0.00703$, which overlaps with all of the phase transition results.

\section{Noise model results}\label{app:plots-with-noise}

We show here the corner plots displaying results of some parameter-estimation runs, including the distributions for the LISA noise parameters $A$ and $P$.
\begin{figure}
  \centering
  \begin{subfigure}[b]{0.5\textwidth}
    \centering
    \includegraphics[width=\textwidth]{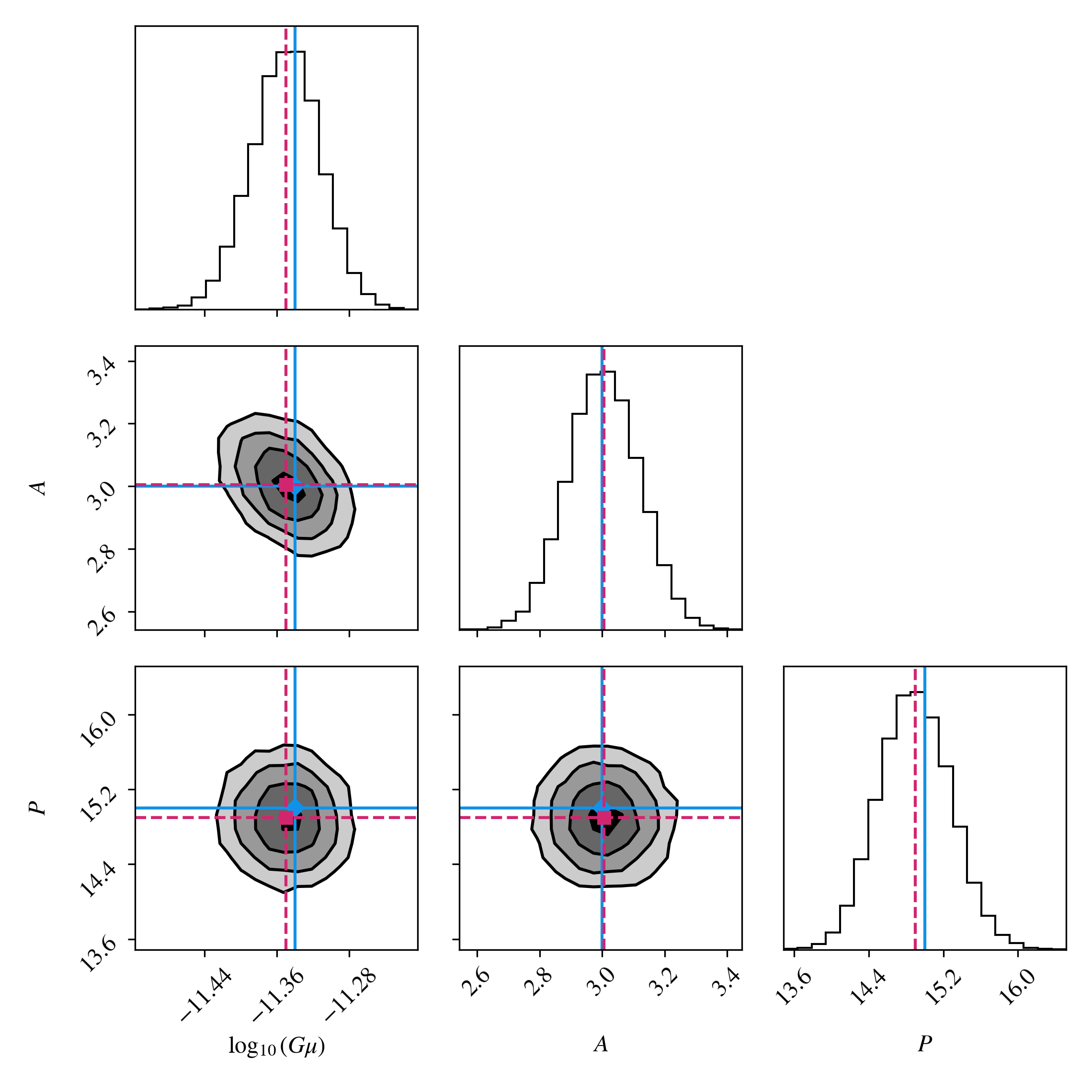}
    \caption{Cosmic strings, BE parameters, na\"ive priors. Compare to Fig.~\ref{fig:corner-stable-n-BE-naive-noiseless}.}
  \end{subfigure}%
  \begin{subfigure}[b]{0.5\textwidth}
    \includegraphics[width=\textwidth]{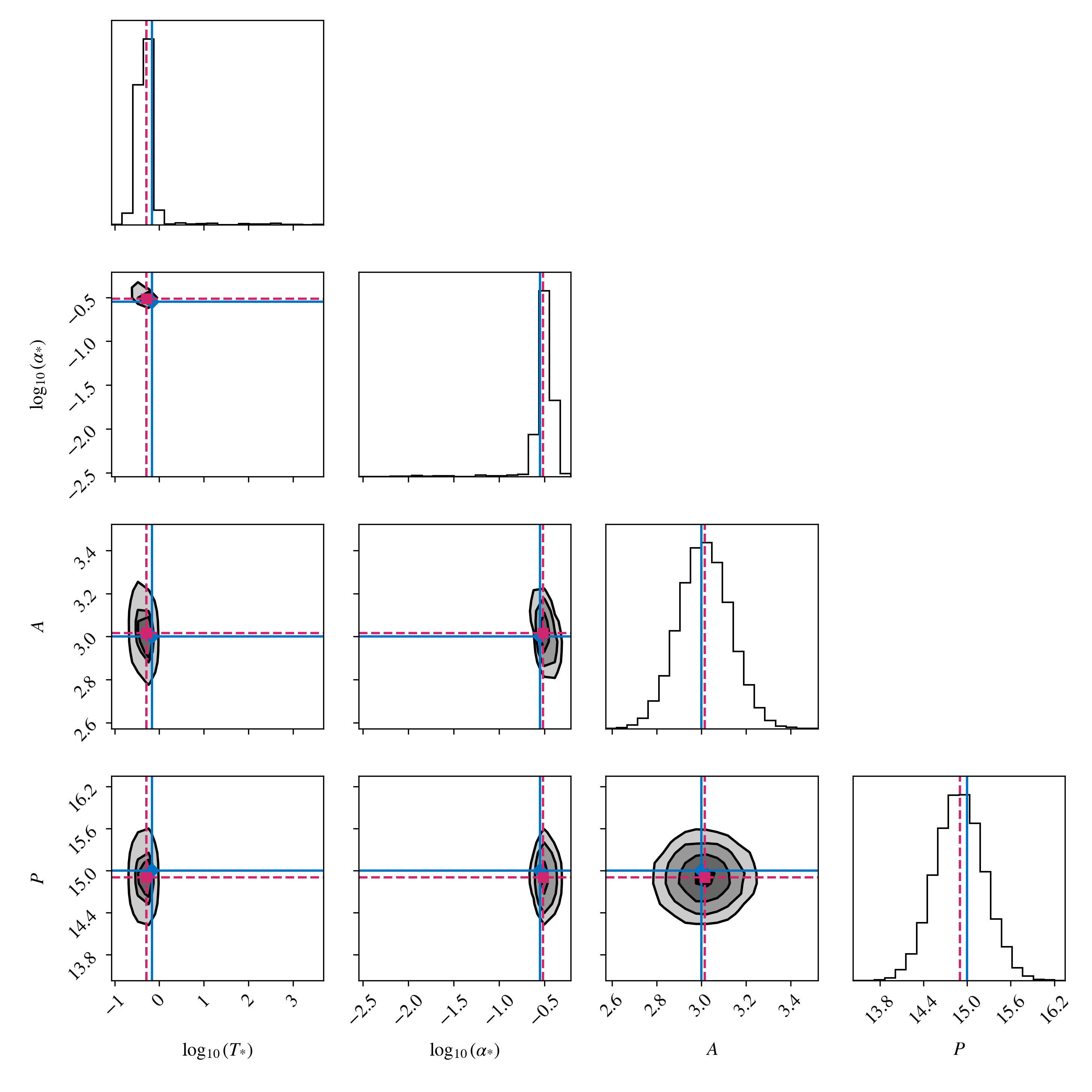}
  \caption{Domain walls, S1 parameters, informed priors. Compare to Fig.~\ref{fig:corner-dw-sm-S1-noiseless}.}
  \end{subfigure}
  \caption{Selected corner plots from the main text, with noise included.}\label{fig:corner-with-noise}
\end{figure}

The noise parameters were universally well-recovered across all model and parameter-set combinations, with $\gamma = 0.0782\pm 0.0380$ in a range $[0.00609,0.199]$; we observe no significant trends in $\gamma$ with model or parameter-set. They also indicated moderate information gains in $R$ and $D_\text{KL}$, both of which vary with model and parameter-set; broadly, each value increases when the SNR decreases. The smallest averages come in the domain wall S2 case, with $R=5.61\pm 0.0286$ and $D_\text{KL}=2.49\pm 0.0321$. The largest averages were for the phase transitions, where there is no meaningful variation when the parameter values change: $R=10.4\pm 0.0562$ and $D_\text{KL}=3.70\pm 0.0411$ averaged for all phase transition runs.

\end{document}